\documentclass[letterpaper]{article}
\usepackage{aaai2027}
\usepackage[hyphens]{url}
\usepackage{graphicx}
\usepackage{natbib}
\usepackage{caption}
\usepackage{booktabs}
\usepackage{colortbl}
\usepackage{array}
\usepackage{tabularx}
\usepackage{amsmath}
\usepackage{amssymb}
\usepackage{placeins}
\usepackage{tikz}
\usetikzlibrary{arrows.meta,fit,positioning}

\definecolor{DropRed}{HTML}{B23A48}

\title{STAV: Validating Access-Control Vulnerabilities via Latent Policy
Recovery and Witness-Guided State Exploration}
\author{
    Wenyang Zhang\textsuperscript{\rm 1},
    Huijuan Zhu\textsuperscript{\rm 1}\corresponding,
    Changyu Dong\textsuperscript{\rm 2}\corresponding
}
\affiliations{
    \textsuperscript{\rm 1}Jiangsu University\\
    \textsuperscript{\rm 2}Guangzhou University\\
    3220608088@stmail.ujs.edu.cn, huijuanzhu@ujs.edu.cn, Changyu.dong@gmail.com
}

\begin{document}
\maketitle

\begin{abstract}
Smart contracts execute financial and administrative operations on blockchains,
making authorization errors disastrous because they directly expose both
digital assets and protocol control to attackers. Existing methods for detecting
access-control vulnerabilities primarily rely on explicit authorization checks
or predefined security properties. However, such methods fail in DeFi
protocols, where the intended authorization policy is often latent across
distributed contract behaviors. Moreover, authorization violations may only emerge through
identity-consistent multi-transaction state changes. We present STAV, an
agent-based framework that validates access-control vulnerabilities through
latent authorization policy recovery and witness-guided state exploration.
STAV organizes LLM reasoning into two grounded loops, each governed by a
distinct agent. The Policy Agent infers authorization semantics from program
evidence, while the Witness Agent conducts witness-guided state exploration
with symbolic-execution feedback. Evaluation
on real-world CVE cases and DeFi protocols shows that STAV surpasses leading
program-analysis tools and LLM-based detectors. Additional evidence from
independent policy reviews, targeted component studies, and validated witness
traces indicates that STAV delivers interpretable authorization rules
together with SMT-confirmed exploit reachability, without sacrificing
practical efficiency or affordability.
\end{abstract}

\section{Introduction}

Smart contracts now serve as the execution substrate of decentralized finance,
where program logic directly governs asset transfers and protocol
administration~\citep{actoolbench,zhou2023defi}. Because deployed contracts
execute autonomously and are difficult to patch, a single authorization error
can expose both protocol assets and administrative control. Access-control
vulnerabilities expose this risk by allowing an identity outside the
intended authorization boundary to execute a sensitive operation. The OWASP
2026 Smart Contract Top 10 ranks access control first; its accompanying
analysis of 2025 incidents records 30 incidents and approximately \$220.0
million in losses~\citep{owasp2026}.

\begin{figure}[t]
\centering
\begingroup
\definecolor{FigCanvasFill}{HTML}{F1F4F8}
\definecolor{FigPanelFill}{HTML}{FFFFFF}
\definecolor{FigHeaderFill}{HTML}{F7F9FC}
\definecolor{FigPanelRule}{HTML}{C4CDD8}
\definecolor{FigShadowInk}{HTML}{26364A}
\definecolor{FigHeaderInk}{HTML}{17191D}
\definecolor{FigCodeInk}{HTML}{20242B}
\definecolor{FigCodeBlue}{HTML}{1746C7}
\definecolor{FigCodeViolet}{HTML}{6B3FA0}
\definecolor{FigLineInk}{HTML}{68717C}
\definecolor{FigVulnRed}{HTML}{C62828}

\newcommand{\figkw}[1]{\textcolor{FigCodeBlue}{\bfseries #1}}
\newcommand{\figty}[1]{\textcolor{FigCodeViolet}{\bfseries #1}}

\begin{tikzpicture}[
  x=1cm,
  y=1cm,
  line cap=round,
  line join=round,
  figcode/.style={
    anchor=base west,
    inner sep=0pt,
    text=FigCodeInk,
    font=\ttfamily\fontsize{7.00}{7.70}\selectfont
  },
  figcodelong/.style={
    anchor=base west,
    inner sep=0pt,
    text=FigCodeInk,
    font=\ttfamily\fontsize{6.25}{6.95}\selectfont
  },
  figstepnode/.style={
    circle,
    draw=FigVulnRed,
    fill=white,
    line width=0.65pt,
    minimum size=4.1mm,
    inner sep=0pt,
    text=FigVulnRed,
    font=\sffamily\bfseries\fontsize{6.2}{6.8}\selectfont
  },
  figleader/.style={
    draw=FigVulnRed,
    densely dashed,
    line width=0.55pt
  },
  figflow/.style={
    draw=FigVulnRed,
    line width=0.65pt,
    -{Stealth[length=1.55mm,width=0.95mm]}
  }
]
  \path[use as bounding box] (-0.06,-0.07) rectangle (8.28,8.07);

  \fill[FigCanvasFill] (-0.06,-0.07) rectangle (8.28,8.07);
  \fill[FigShadowInk,opacity=0.020,rounded corners=1.15mm]
    (0.16,-0.02) rectangle (8.25,7.88);
  \fill[FigShadowInk,opacity=0.030,rounded corners=1.10mm]
    (0.12,0.00) rectangle (8.21,7.91);
  \fill[FigShadowInk,opacity=0.045,rounded corners=1.00mm]
    (0.09,0.02) rectangle (8.18,7.93);

  \fill[FigPanelFill,rounded corners=0.9mm]
    (0.04,0.05) rectangle (8.15,7.95);
  \fill[FigHeaderFill,rounded corners=0.9mm]
    (0.04,7.36) rectangle (8.15,7.95);
  \fill[FigHeaderFill] (0.04,7.36) rectangle (8.15,7.82);
  \draw[FigPanelRule,rounded corners=0.9mm,line width=0.55pt]
    (0.04,0.05) rectangle (8.15,7.95);
  \draw[FigPanelRule,line width=0.45pt] (0.04,7.36) -- (8.15,7.36);

  \node[anchor=west,inner sep=0pt,text=FigHeaderInk,
        font=\sffamily\bfseries\fontsize{8.35}{9.15}\selectfont]
    at (0.26,7.66) {TokenSale.sol};
  \node[anchor=east,inner sep=0pt,text=FigLineInk,
        font=\sffamily\fontsize{7.80}{8.55}\selectfont]
    at (7.92,7.66) {CVE-2020-17753};

  \draw[FigVulnRed,rounded corners=0.75mm,line width=0.60pt]
    (0.55,5.890) rectangle (5.48,6.440);
  \draw[FigVulnRed,rounded corners=0.75mm,line width=0.60pt]
    (0.55,4.485) rectangle (5.48,4.820);
  \draw[FigVulnRed,rounded corners=0.75mm,line width=0.60pt]
    (0.55,1.035) rectangle (6.65,1.300);

  \node[figcode] at (0.38,7.050)
    {\figkw{mapping}(\figty{address} => \figty{bool}) rc;};
  \node[figcode] at (0.38,6.780)
    {\figkw{event} NewRC(\figty{address} contr);};

  \node[figcode] at (0.38,6.510)
    {\figkw{function} addMeByRC() \figkw{public} \{};
  \node[figcode] at (0.72,6.240)
    {\figkw{require}(tx.origin == owner);};
  \node[figcode] at (0.72,5.970)
    {rc[msg.sender] = \figkw{true};};
  \node[figcode] at (0.72,5.660)
    {\figkw{emit} NewRC(msg.sender);};
  \node[figcode] at (0.38,5.390) {\}};

  \node[figcode] at (0.38,4.890)
    {\figkw{modifier} onlyRC() \{};
  \node[figcode] at (0.72,4.620)
    {\figkw{require}(rc[msg.sender]);};
  \node[figcode] at (0.72,4.350) {\_;};
  \node[figcode] at (0.38,4.080) {\}};

  \node[figcode] at (0.38,3.540)
    {\figkw{function} buyFromRC(};
  \node[figcode] at (0.72,3.270)
    {\figty{address} \_buyer,};
  \node[figcode] at (0.72,3.000)
    {\figty{uint256} \_rcTokenValue,};
  \node[figcode] at (0.72,2.730)
    {\figty{uint256} \_remainingTokens};
  \node[figcodelong] at (0.38,2.460)
    {) onlyRC isBuyable \figkw{public} \figkw{payable}};
  \node[figcode] at (0.72,2.190)
    {\figkw{returns} (\figty{uint256}) \{};
  \node[figcode] at (0.72,1.920)
    {\figty{uint256} tokenAmount =};
  \node[figcodelong] at (1.06,1.650)
    {msg.value.mul(oneToken).div(tokenValue);};
  \node[figcode] at (0.72,1.380) {...};
  \node[figcodelong] at (0.72,1.110)
    {tokenContract.\figkw{transfer}(\_buyer, tokenAmount);};
  \node[figcodelong] at (0.72,0.840)
    {\figkw{emit} Buy(\_buyer, tokenAmount, \_ambassador);};
  \node[figcode] at (0.72,0.570)
    {\figkw{return} tokenAmount;};
  \node[figcode] at (0.38,0.300) {\}};

  \node[figstepnode] (figsone) at (7.18,6.105) {1};
  \node[figstepnode] (figstwo) at (7.18,4.620) {2};
  \node[figstepnode] (figsthree) at (7.18,1.110) {3};

  \draw[figleader] (5.48,6.105) -- (figsone.west);
  \draw[figleader] (5.48,4.620) -- (figstwo.west);
  \draw[figleader] (6.65,1.110) -- (figsthree.west);

  \draw[FigPanelRule,line width=0.55pt]
    (7.52,6.440) -- (7.70,6.440) -- (7.70,5.890) -- (7.52,5.890);
  \node[anchor=center,inner sep=0pt,text=FigLineInk,
        font=\sffamily\bfseries\fontsize{6.35}{7.0}\selectfont]
    at (7.91,6.133) {Tx 1};

  \draw[figflow] (figsone.south) -- (figstwo.north);
  \node[anchor=east,inner sep=0pt,text=FigVulnRed,
        font=\ttfamily\fontsize{6.35}{7.0}\selectfont]
    at (6.90,5.360) {persist rc[msg.sender]};

  \draw[figflow] (figstwo.south) -- (figsthree.north);
  \node[anchor=east,inner sep=0pt,text=FigVulnRed,
        font=\ttfamily\fontsize{6.35}{7.0}\selectfont]
    at (6.90,2.150) {same key: guard passes};

  \draw[FigPanelRule,line width=0.55pt]
    (7.52,4.820) -- (7.70,4.820) -- (7.70,1.035) -- (7.52,1.035);
  \node[anchor=center,inner sep=0pt,text=FigLineInk,
        font=\sffamily\bfseries\fontsize{6.35}{7.0}\selectfont]
    at (7.91,2.895) {Tx 2};
\end{tikzpicture}
\endgroup
\caption{How access-control vulnerabilities can span two transactions, as in
CVE-2020-17753. The first call grants permission to an unintended helper, and
the second uses that permission to reach the sensitive transfer.}
\label{fig:motivating-example}
\end{figure}
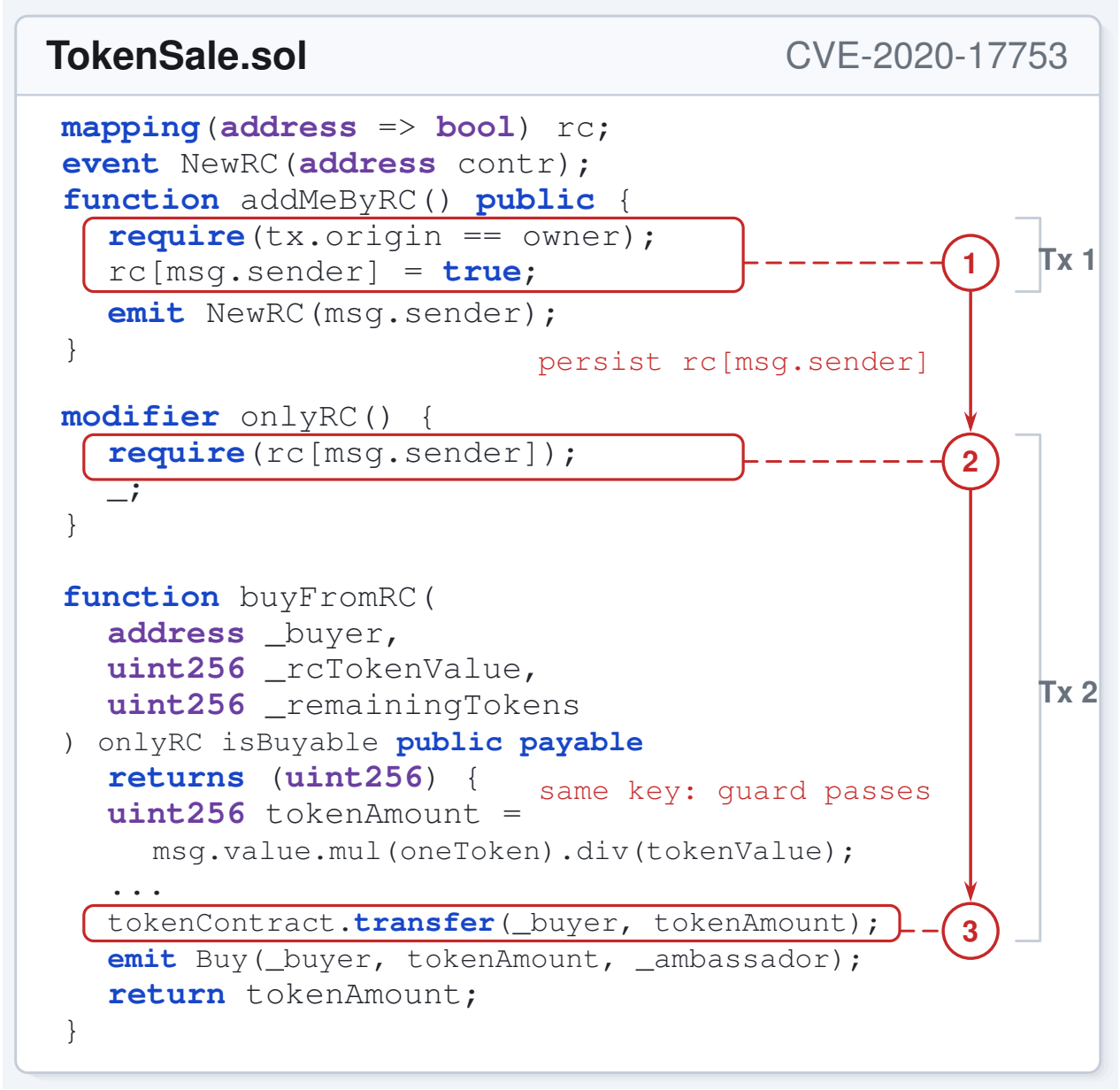

Detecting such vulnerabilities requires more than identifying an access check
in the code. An access check can be locally correct even when the contract
grants permission to the wrong account or binds that permission to the wrong
state object. An analyzer must therefore infer the authorization boundary
intended for a sensitive operation and determine whether a feasible execution
can violate it. This is particularly challenging in DeFi protocols, where
authorization state may be written in one function and later used through
persistent storage. Figure~\ref{fig:motivating-example} exemplifies this
pattern with the \texttt{addMeByRC} vulnerability documented as
CVE-2020-17753~\citep{nvd_cve_2020_17753}. The function verifies the
transaction origin
(\texttt{tx.origin}) as an owner but records membership for the immediate caller
(\texttt{msg.sender}); when the owner calls through an untrusted helper, that
helper later uses the membership to reach \texttt{buyFromRC}. The violation is
therefore an authorization-identity mismatch between the account that justifies
authority and the account that receives and exercises it.

Recent advances in LLM-based auditing have made this goal increasingly
attainable. LLMs can interpret smart-contract source code and generate
plausible vulnerability hypotheses~\citep{llm_smartaudit,iaudit,gptscan}.
However, DeFi access-control vulnerabilities often emerge from state-dependent
mismatches between intended
authority and reachable contract behavior. The governing authorization
semantics may be implicit, and a violation may surface only after earlier
transactions establish the relevant state. One-shot model judgments based on
raw source code or fixed program slices are insufficiently grounded in the
program evidence that links a permission decision to its later use. Moreover,
empirical evaluation of ChatGPT-based detection reports limited precision,
answer instability, and context-length constraints~\citep{chatgpt2025}.
Validating a suspected exploit further requires execution-semantic
evidence~\citep{v2e}. AChecker recovers implemented access-control checks from
caller- and storage-dependent bytecode flows and uses symbolic analysis to
filter potentially intended behavior~\citep{achecker}. Large-scale scanner
evaluation nonetheless documents substantial disagreement and weak
ground-truth performance~\citep{sendner2024scanners}. These artifacts
characterize implemented behavior while leaving the intended authorization
boundary unresolved.

This setting gives rise to two challenges.

\paragraph{Challenge 1. Recovering latent authorization policies.}
Without a trusted specification, the intended policy for a sensitive operation
must be inferred from the same implementation that may violate it. The central
difficulty is separating program evidence that reflects intended authority
from behavior introduced by the vulnerability. Relevant evidence may also lie
beyond the target function, allowing several interpretations to fit the local
code without capturing the authorization boundary the operation is expected to
enforce.

\paragraph{Challenge 2. Constructing state-continuous witnesses.}
A policy violation is valid only if the target can be reached through a
feasible execution that preserves the relevant identity across transactions.
Earlier calls must create the precise persistent state later consumed by the
target, while every accepted step changes the conditions for the next. A
sequence constitutes a witness only when its individually feasible calls
compose toward the same unauthorized execution.

To address these challenges, we introduce STAV, a framework for validating
access-control vulnerabilities through latent policy recovery and
witness-guided state exploration. Starting from contract source code, STAV
identifies source-distinct transitions whose effects require authorization and
treats each transition as a validation target. For every target, it constructs
an Authorization Evidence Graph (AEG) that links the transition to relevant
authorization decisions and persistent state relations. This target-centered
representation provides a program-grounded reasoning space in which the Policy
Agent recovers a source-grounded authorization condition.

STAV then validates whether the recovered condition can be violated. For a
restricted target, the Witness Agent attempts the target under an unprivileged
account. If execution fails, symbolic execution exposes the blocking condition,
and the agent plans one state-preparing transaction whose bindings remain
consistent with the target policy. The transaction is accepted only after symbolic
execution confirms its feasibility and state effect. This feedback loop turns
sequence generation into validated state exploration. Language models propose
authorization and transaction hypotheses, while deterministic components
ground them in program evidence and validated state updates.

We evaluate STAV on expert-reviewed CVE and DeFi benchmarks and further audit
the recovered policies against independently adjudicated specifications. STAV recovers
all 16 CVE anchors and achieves the strongest end-to-end performance on DeFi.
It substantially outperforms both
program-analysis and LLM-based baselines. The
policy audit confirms that recovered authorization conditions agree with
independent human specifications, while witness-guided exploration provides
symbolic-execution-backed reachability evidence for most retained DeFi findings.

We make four contributions.
\begin{itemize}
    \item We formulate detecting access-control vulnerabilities over
    source-distinct sensitive transitions using an explicit latent authorization
    policy and an identity-consistent witness-based reachability criterion.
    \item We introduce a target-centered Authorization Evidence Graph and an
    evidence-directed policy induction procedure. Together, they organize
    dispersed authorization evidence and recover the intended policy separately
    from the checks already implemented in code.
    \item We develop witness-guided state exploration. The Witness Agent
    translates symbolic execution feedback into the next causal state objective
    and instantiates a binding-consistent transaction from the state reached so
    far.
    \item We conduct extensive experiments on expert-reviewed CVE and DeFi
    benchmarks. The results show that STAV outperforms eight baselines in
    access-control vulnerability validation. Independent policy audits and
    reachability evidence further support its findings.
\end{itemize}

\begin{figure*}[!t]
\centering
\includegraphics[width=\textwidth]{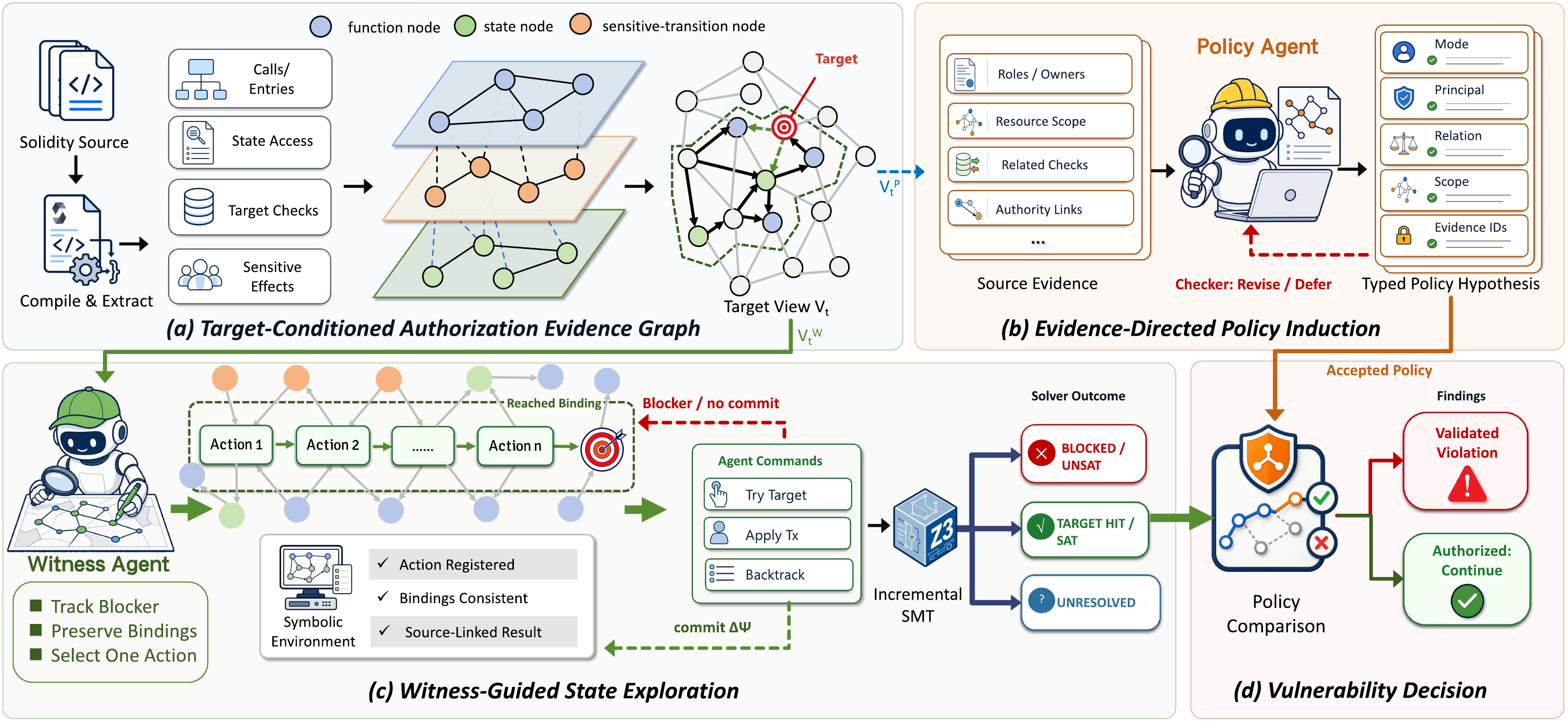}
\caption{Overview of STAV's target-centered reasoning. The AEG provides
source-grounded evidence for evidence-directed policy induction and
witness-guided state exploration. The Policy Agent refines a typed policy
hypothesis through grounding feedback, while the Witness Agent updates state
exploration through execution feedback. The accepted policy and reached binding
meet at the final vulnerability decision.}
\label{fig:stav-overview}
\end{figure*}

\section{Related Work}

\paragraph{Program Analysis and Authorization Security.}
Slither exposes a reusable Solidity representation for static
detectors~\citep{feist2019slither}. SMARTIAN combines static and dynamic
data-flow analyses for fuzzing~\citep{smartian}. ConFuzzius adds
dependency-aware constraint solving~\citep{confuzzius}. Ethainter tracks
composite vulnerabilities across information flows~\citep{ethainter}. SAILFISH
targets state-inconsistency bugs~\citep{sailfish}. VerX verifies temporal safety
across transactions~\citep{verx}. SPCon mines role--permission patterns from
transaction histories~\citep{spcon}. AChecker identifies caller-to-critical
instruction flows through bytecode-level data-flow analysis and uses symbolic
analysis to filter infeasible or intended cases~\citep{achecker}. PrettySmart
detects permission
re-delegation~\citep{prettysmart}. ZepScope analyzes insecure OpenZeppelin
usage~\citep{zepscope}. AVVerifier detects address-verification
flaws~\citep{avverifier}. Zhang et al. study the exploitability of reported
bugs~\citep{demystifying2023}. Sendner et al. benchmark Ethereum scanners at
scale~\citep{sendner2024scanners}. ACFix mines RBAC patterns for access-control
repair~\citep{acfix}. Liu et al. trace vulnerabilities propagated from
OpenZeppelin~\citep{demystifying_oz2025}. ACToolBench curates 180 real-world
access-control vulnerabilities from CVE records, DeFiHackLabs incidents, and
Code4rena audits~\citep{actoolbench}. Existing analyzers recover implemented
security structure or exploitability evidence, but do not jointly infer a
target-specific latent authorization policy and validate it through
state-continuous execution.

\paragraph{Learning and LLM-Based Smart-Contract Analysis.}
MTVHunter uses instruction-denoising and semantic-complementary teachers to
enrich bytecode representations~\citep{sun2025mtvhunter}. BugSweeper learns
function-level graph representations~\citep{lee2026bugsweeper}. GPTScan
combines scenario matching with static confirmation~\citep{gptscan}. GPTLens
uses an
auditor--critic dialogue~\citep{gptlens}. SmartInv learns invariants from
multimodal program evidence~\citep{smartinv}. PropertyGPT generates properties
for symbolic verification~\citep{propertygpt}. iAudit combines fine-tuning with
agent-based review~\citep{iaudit}. Wei et al. coordinate specialized auditing
agents~\citep{llm_smartaudit}. ACTaint uses a Critical Variable Dependency
Graph to guide sink identification and agent-based taint
analysis~\citep{actaint}. PromFuzz targets functional bugs through
LLM-guided composite analysis~\citep{promfuzz}. SAEL uses an adaptive
mixture-of-experts detector~\citep{sael}. Chen et al. empirically evaluate
ChatGPT for smart-contract vulnerability detection and identify limited
precision, answer uncertainty, and context-length
constraints~\citep{chatgpt2025}. Existing learning-based systems improve
detection or explanation, but leave target-conditioned authorization grounding
and execution-checked policy validation unresolved.

\section{Methodology}
\label{sec:stav}

\subsection{Task Definition}
\label{sec:task}

We define a \emph{sensitive transition} as a source-distinct program effect
that can alter protected assets or protocol control and therefore requires
authorization. STAV treats each such transition reachable from an externally
callable entry as a validation target. For every target, a latent policy
specifies which principals may reach it, while a witness records the
transaction sequence through which a particular principal does so. Formally,
a target is represented as
$t=\langle id_t,f_t,op_t,o_t,\varphi_t\rangle$, where $id_t$ is its
source-stable identifier, $f_t$ is the external entry,
$op_t$ is the sensitive operation, $o_t$ is the affected object, and
$\varphi_t$ is the path condition that reaches it. A concrete transaction is
$\tau_i=\langle f_i,c_i,\mathbf{x}_i\rangle$, in which principal $c_i$ invokes
$f_i$ with inputs $\mathbf{x}_i$. A witness is a finite, nonempty sequence
$\omega=\langle\tau_1,\ldots,\tau_\ell\rangle$.

STAV formulates detection as the joint recovery of a typed authorization
policy hypothesis and a target-reaching witness. It recovers
$\widehat H_t$ from program evidence and constructs a witness whose final
target execution
realizes a caller--resource binding
$\beta_{\omega,t}$. Given an initially unprivileged principal $p_A$, an access
control violation satisfies
\begin{equation}
\operatorname{ACV}(t)
\iff
\exists\omega.\;
\operatorname{Reach}(\omega,t;p_A)
\land
\neg A_{\widehat H_t}(\beta_{\omega,t})
\label{eq:task}
\end{equation}
where $\operatorname{Reach}$ requires every transaction in $\omega$ to
complete and the final transaction to execute the exact target.
The hypothesis $\widehat H_t$ induces an authorization predicate
$A_{\widehat H_t}$ for $t$, and $\beta_{\omega,t}$ records the principal and
affected object realized at that execution. The remainder of this section
defines how STAV mines a typed authorization policy hypothesis for the target,
constructs the transaction sequence witness, and evaluates reachability and
authorization evidence on the same target execution.

\subsection{Overall Architecture}
\label{sec:overview}
\label{sec:architecture}

Figure~\ref{fig:stav-overview} presents two reasoning processes organized
around the same sensitive target. An Authorization Evidence Graph (AEG)
provides a shared target view $\mathcal V_t$ that connects the target to
relevant authorization evidence and persistent state effects. Over this view,
policy recovery concerns semantic uncertainty about the intended authorization
relation, whereas witness construction concerns temporal uncertainty about the
state carried across transactions.

The Policy Agent maintains a typed authorization hypothesis and the evidence
supporting its current fields. It can inspect a target-relevant relation or
submit the current hypothesis for grounding. The returned evidence or
field-level conflict becomes the observation used in the next round. This
interaction turns distributed source fragments into a target-specific policy
whose principal, relation, and scope remain linked to their provenance.

When the accepted policy identifies restricted access, the Witness Agent
maintains a memory of the confirmed transaction prefix and the state reached so
far. It proposes one source-linked action and receives a state change or
blocker from the execution environment. The accepted policy and the
target-reaching witness meet at the final decision, where the realized binding
is compared with the recovered authorization relation. The language models
make the semantic choices within these loops, while program-derived
observations determine which evidence and state changes may be carried
forward.

\subsection{Target-Conditioned Authorization Evidence Graph}
\label{sec:aeg}

The AEG is the shared reasoning representation for both agents. Authorization
evidence in DeFi is often distributed across functions and state updates, while
raw source provides no explicit relation indicating which principal or object
a visible check governs. The AEG preserves these relations around one target
before either agent begins inference. Two accesses to the same permission table
therefore remain different evidence when they refer to different principals or
objects.

The extracted records form the Authorization Evidence Graph
\begin{equation}
G_{\mathrm{AEG}}=
\bigl(V_F\uplus V_S\uplus V_T,\,
E_{\mathrm c}\cup E_{\mathrm r}\cup E_{\mathrm w}\cup E_{\mathrm x}\bigr)
\label{eq:aeg}
\end{equation}
where $V_F$ represents executable program actions, $V_S$ represents state that
persists across transactions, and $V_T$ represents exact sensitive
transitions. The edge sets record calls, state reads, state updates, and
target-relevant effects. Every relation retains its source provenance and the
binding expression needed to distinguish the principal or object to which it
applies.

For each target, STAV extracts a bounded view $\mathcal V_t$ with two
conceptual projections. The policy projection $\mathcal V_t^P$ connects the
target to evidence that explains its expected authorization. The witness
projection $\mathcal V_t^W$ connects target-dependent state to earlier actions
that may establish or modify it. Both projections are obtained from the same
source records by retaining the implemented target path, following its
conditions to persistent state, and linking that state to relevant callable
actions. When the target lies in an implemented callee, the view preserves the
external entry and the argument bindings recovered along the call path.

\begin{figure}[t]
  \centering
  \includegraphics[width=\columnwidth]{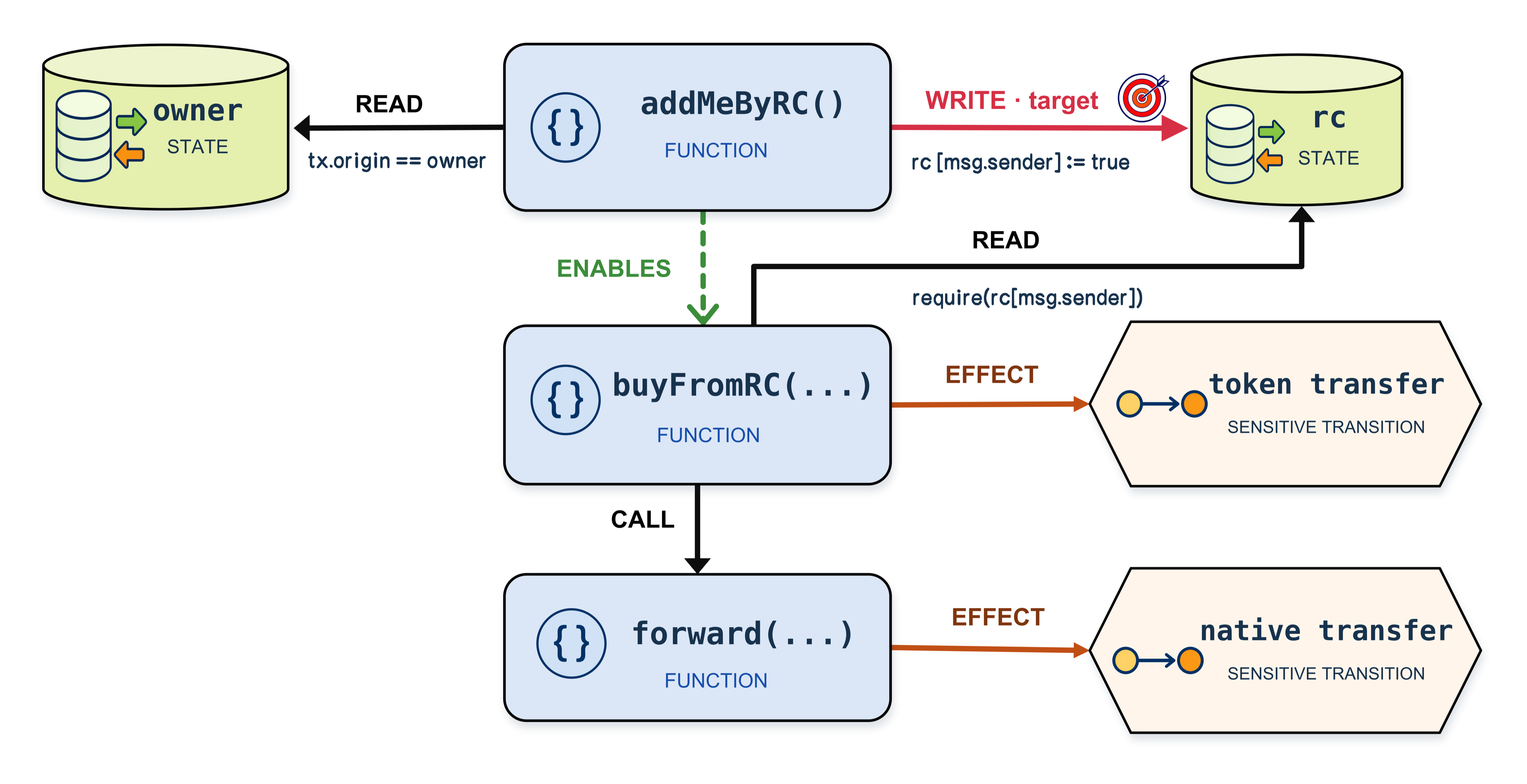}
  \caption{Target-centered AEG for CVE-2020-17753. Solid edges encode call and
  state/effect evidence; the dashed \textsc{Enables}
  edge connects permission establishment to downstream use.}
  \label{fig:aeg-motivating-example}
\end{figure}

The Policy Agent reads $\mathcal V_t^P$ as relational evidence about who should
be authorized. The Witness Agent reads $\mathcal V_t^W$ as causal evidence
about which earlier actions may affect the target state.
Figure~\ref{fig:aeg-motivating-example} instantiates these views for the
motivating contract, where the derived \textsc{Enables} edge connects
permission establishment to its downstream use.

\subsection{Evidence-Directed Policy Induction}
\label{sec:policy}

\begin{figure}[t]
  \centering
  \includegraphics[width=\columnwidth]{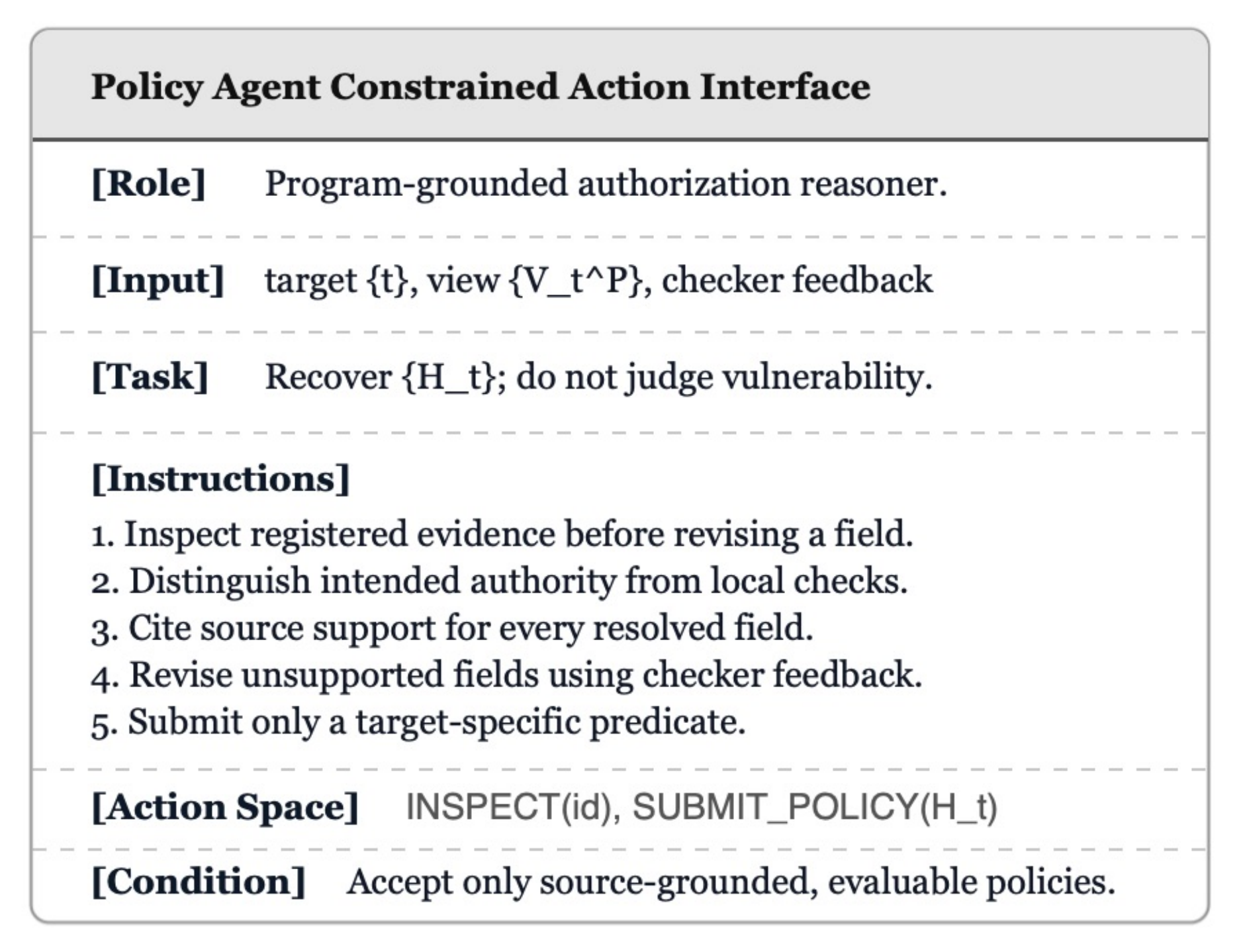}
  \caption{Constrained action interface of the Policy Agent. The interface
  restricts policy induction to registered target-view evidence, while
  deterministic grounding accepts only source-grounded and evaluable
  authorization conditions.}
  \label{fig:policy-agent-prompt}
\end{figure}

The Policy Agent addresses policy identifiability as hypothesis refinement
under incomplete evidence. Its reasoning state is a typed authorization
hypothesis together with the source relations supporting each resolved field.
This state separates uncertainty about whether access is restricted, which
principal holds the authority, how that authority is expressed, and which
resource it covers.
Figure~\ref{fig:policy-agent-prompt} summarizes the constrained action
interface used in this refinement loop. The card abstracts the system prompt
into the agent's role, inputs, task, instructions, action space, and admission
condition. A submitted policy is accepted only after the checker resolves its
cited records in the target view, verifies that the fields describe a
consistent target-specific relation, and lowers the policy to an evaluable
authorization predicate.

At round $r$, the hypothesis is
\begin{equation}
\widetilde H_t^{(r)}
=
\langle m_t,p_t,\rho_t,s_t,J_t\rangle
\label{eq:policy}
\end{equation}
where $m_t\in\{\mathsf{restricted},\mathsf{public\mbox{-}safe},
\mathsf{defer}\}$ is the access mode, $p_t$ is the expected principal or
principal family, $\rho_t$ is its authorization relation, $s_t$ is its global
or object-specific scope, and $J_t$ contains the supporting evidence
identifiers. These identifiers provide source provenance for the proposed
policy; its authorization predicate is evaluated on the binding realized at
the target.

Let $h_r$ contain the current hypothesis and the evidence observed so far. The
Policy Agent selects one of two actions
\begin{equation}
\begin{aligned}
a_r^P
&=
\pi_P(t,\mathcal V_t^P,h_r)\\
&\in
\{\operatorname{Inspect}(j),\,
\operatorname{Submit}(\widetilde H_t^{(r)})\}
\end{aligned}
\label{eq:policy-action}
\end{equation}
An inspection selects a registered relation tied to an ambiguous policy field
and extends the evidence available in $h_r$. A submission indicates that the
observed relations support a complete target-specific interpretation. For
example, one observation may identify an administrator as the relevant
principal, while another shows that the authority applies only to one asset.
The latter narrows the scope without discarding the grounded principal.

A deterministic checker resolves the cited evidence and tests whether the
submitted fields jointly define an evaluable authorization predicate.
\textsc{Accept} is returned only when the hypothesis is source-grounded,
internally consistent, and target-specific. Otherwise, \textsc{Revise} or
\textsc{Defer} identifies the unsupported field and supplies the observation
for the next round. The checker derives this feedback from the program
representation, preserving supported fields while the unresolved relation is
reconsidered.

Acceptance establishes the interface invariant that every restricted policy
entering witness planning has a target-specific authorization predicate.
An accepted public-safe policy yields \textsc{Nonviolation}; an accepted
restricted policy supplies both the expected authorization relation and the
binding constraints used by the Witness Agent.

\subsection{Witness-Guided State Exploration}
\label{sec:witness}

\begin{figure}[t]
  \centering
  \includegraphics[width=\columnwidth]{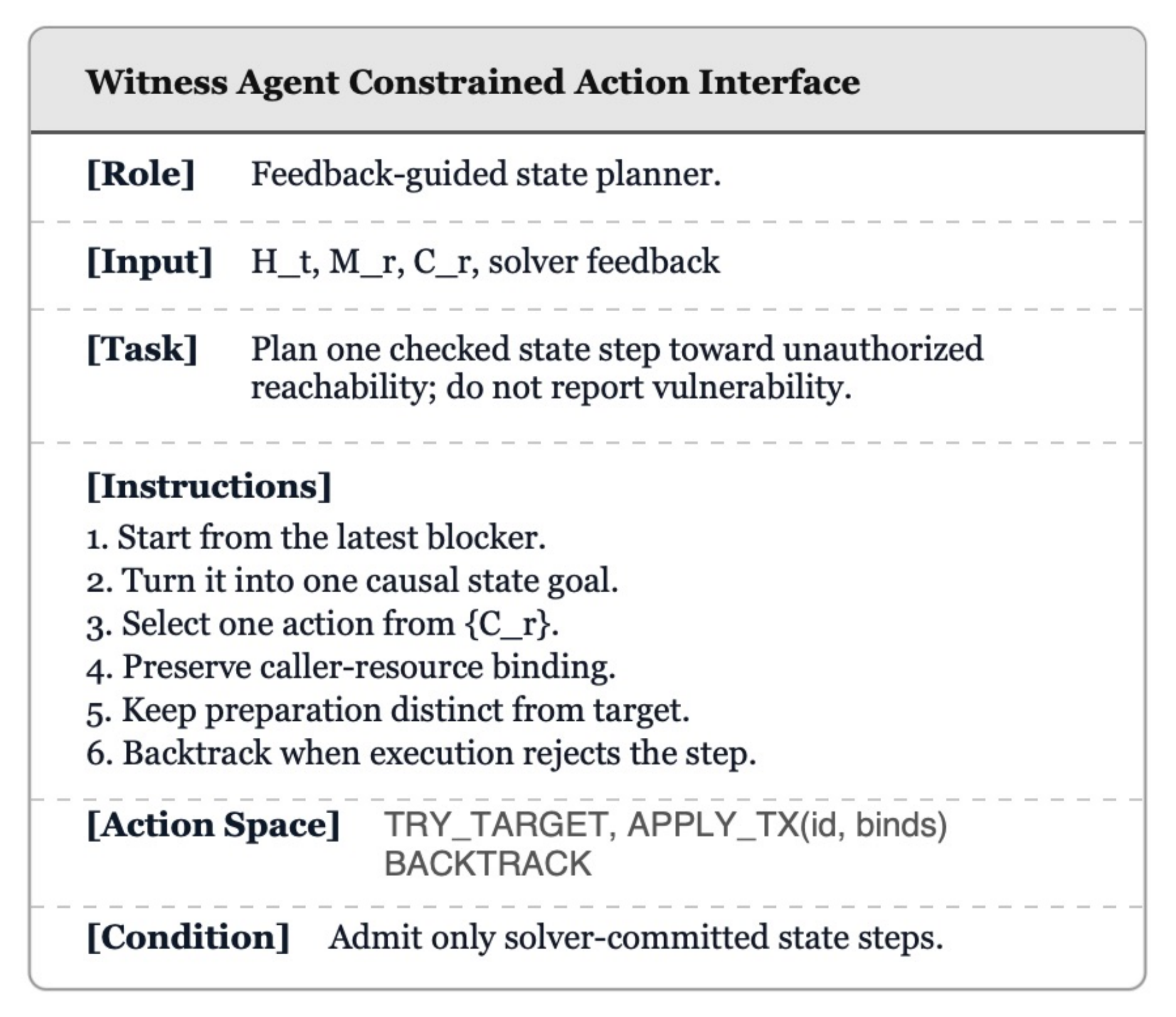}
  \caption{Constrained action interface of the Witness Agent. The interface
  limits planning to one blocker-conditioned action per round; symbolic execution
  validates each step before it is admitted into the witness.}
  \label{fig:witness-agent-prompt}
\end{figure}

The Witness Agent addresses cross-transaction state continuity through
incremental planning in an execution environment. Its
reasoning state records what has already been confirmed, which state that
prefix produced, the identity--object relation carried across transactions,
and why the latest target attempt could not yet proceed.
Figure~\ref{fig:witness-agent-prompt} summarizes the constrained action
interface used by the Witness Agent. The interface restricts the model to one
blocker-conditioned action at a time, while symbolic execution decides whether
the proposed step can enter the witness.

At round $r$, this
trajectory memory is
\begin{equation}
M_r
=
\langle\omega_r,\Psi_r,\beta_r,b_r\rangle
\label{eq:witness-memory}
\end{equation}
where $\omega_r$ is the confirmed transaction prefix, $\Psi_r$ is the
target-relevant state produced by that prefix, $\beta_r$ is the active
caller--resource binding, and $b_r$ is the blocker exposed by the latest target
attempt. Search begins by attempting the target under $p_A$, so the first
failed attempt initializes $b_r$ and grounds subsequent preparation in the
observed blocker.

The witness projection $\mathcal V_t^W$ restricts each round to source-linked
actions that can affect the blocked state relation. This produces a candidate
set $\mathcal C_r$ of registered transaction templates. The templates ensure
that every proposal corresponds to a callable program action, while the
language model decides which candidate is semantically relevant under the
accepted policy and current memory. The Witness Agent proposes
\begin{equation}
q_r
=
\pi_W(\widehat H_t,M_r,\mathcal C_r)
=
\langle g_r,\tau_r\rangle
\label{eq:witness-proposal}
\end{equation}
where $g_r$ is the state relation to establish before reconsidering the target
and $\tau_r$ instantiates one candidate action with a caller and concrete
inputs. Proposing one transaction at a time makes the next environment
observation attributable to that action.

The execution environment returns
\begin{equation}
\begin{aligned}
o_r
&=
\operatorname{Exec}(\Psi_r,\tau_r)\\
&\in
\Bigl\{
\langle\mathsf{commit},\Delta\Psi_r\rangle,\,
\langle\mathsf{blocked},b_{r+1}\rangle,\\
&\qquad
\mathsf{unresolved}
\Bigr\}\\
M_{r+1}
&=
\operatorname{Update}(M_r,o_r)
\end{aligned}
\label{eq:witness-update}
\end{equation}
A committed action extends the confirmed prefix and adds its target-relevant
state change $\Delta\Psi_r$ to the next memory. A blocked action leaves the
confirmed prefix unchanged and returns a new source condition or input
relation. An unresolved observation records an indeterminate action effect.
After a committed state change, the target is
reconsidered from the updated memory.

The model's central decision is to interpret a blocker as a missing state
relation and select an earlier action whose effect is relevant to that
relation. Transaction bindings are conditioned on the accepted policy and the
identity--object relation retained in $M_r$, allowing an effect established in
one call context to remain associated with the later target that consumes it.
STAV implements the execution environment with incremental symbolic execution
backed by Z3~\citep{z3}, which returns source-linked blockers and state changes
for the next agent round. The loop continues until the target is reached or the available
observations remain unresolved, allowing witness length to follow the state
preparation required by the target.

\subsection{Vulnerability Decision}
\label{sec:decision}

Vulnerability determination joins the accepted policy with the binding
realized by the target-reaching witness. Policy acceptance supplies an
evaluable authorization predicate $A_{\widehat H_t}$, while witness
construction supplies $\beta_{\omega,t}$ from the reached target state. An
accepted public-safe policy yields \textsc{Nonviolation}.

For an accepted restricted policy, let
$\Phi_{\mathsf{hit}}(\omega,t;p_A)$ state that the initially unprivileged
principal can complete $\omega$ and execute the exact target. STAV evaluates
\begin{equation}
\Phi_{\mathsf{viol}}(\omega,t;p_A)
=
\Phi_{\mathsf{hit}}(\omega,t;p_A)
\land
\neg A_{\widehat H_t}(\beta_{\omega,t})
\label{eq:violation-query}
\end{equation}
Both terms are evaluated on the same target execution. A satisfiable query
yields \textsc{Violation}; incomplete policy, binding, or execution evidence
remains \textsc{Unresolved}. If the target is reached but the accepted policy
holds, the prefix returns to witness planning as the nonterminal observation
\texttt{reachable-authorized}.

\section{Experiments}
\label{sec:experiments}

Our evaluation measures root-cause localization, recovered-policy accuracy,
and solver-backed witness evidence. Component interventions isolate evidence
grounding and execution validation.

\subsection{Experimental Design}

\textbf{Real-world benchmarks.}
We evaluate STAV on a \textbf{CVE} regression benchmark with 15 contracts and
16 audited vulnerable-function anchors, and a \textbf{DeFi} benchmark of public
incidents curated by ACToolBench~\citep{actoolbench}. The 75-package DeFi archive
contains 847 Solidity top-level definitions and approximately 91.2 KLoC.
The 72 eligible packages contain 74 audited vulnerable functions. All 74 count
toward DeFi Recall, including functions in packages for which a method emits no report.
Transition findings are consolidated
by enclosing function. A report is a true positive only when this function
matches the audited root-cause function and the reported violation is
semantically consistent with the annotated cause.

\textbf{Independent policy audit.}
PolicyAudit-180 contains 90 benchmark-view vulnerable-anchor rows and 90
matched non-vulnerable operations. Before seeing method outputs, three auditors independently derived
a natural-language policy and canonical tuple $\langle$mode, principal,
relation, scope$\rangle$ from evidence withheld from the evaluated systems.
Pre-adjudication agreement is Krippendorff's $\alpha=0.82$; every method
receives the same target and source package.

\textbf{Baselines and protocol.}
We compare against eight baselines spanning program analysis and LLM-centered
auditing. The program-analysis group includes Slither
\citep{feist2019slither}, Semgrep~\citep{semgrep}, AChecker~\citep{achecker},
and ConFuzzius~\citep{confuzzius}. The LLM-centered group includes
ACTaint~\citep{actaint}, GPTScan~\citep{gptscan}, GPTLens~\citep{gptlens}, and
a Zero-shot full-source LLM baseline.
Policy baselines span simple priors, full-source prompting, and one-shot AEG
inference. We ran STAV and all LLM baselines on the same source corpus with the
same token budget, using \texttt{deepseek-v4-flash}, JSON outputs, temperature 0,
and random seed 42. We retained case records for replay and audit.

\textbf{Metrics.}
We report function-level Precision, Recall, and F1, category F1, and reports per
package. Exact Policy Agreement requires equivalence to the adjudicated policy.
Witness measures cover target matching, SMT evidence, EVM replay, and
multi-transaction traces. Detailed protocols appear in the supplement.

\begin{table*}[!t]
\centering
\small
\renewcommand{\arraystretch}{1.04}
\begin{tabular*}{\textwidth}{@{\extracolsep{\fill}}lrrrrrrrrrrr@{}}
\toprule
& \multicolumn{3}{c}{\textbf{CVE}} &
\multicolumn{3}{c}{\textbf{DeFi}} &
\multicolumn{3}{c}{\textbf{DeFi Category F1-score}} &
\multicolumn{2}{c}{\textbf{Summary}} \\
\cmidrule(lr){2-4}\cmidrule(lr){5-7}\cmidrule(lr){8-10}\cmidrule(lr){11-12}
\textbf{Approach}
& \textbf{Prec.} & \textbf{Rec.} & \textbf{F1}
& \textbf{Prec.} & \textbf{Rec.} & \textbf{F1}
& \textbf{PrivEsc} & \textbf{LackAC} & \textbf{Val/Auth}
& \textbf{Cat. Macro} & \textbf{Rep./Pkg.} \\
\midrule
Slither & \textbf{100.00} & 6.25 & 11.76 & 16.67 & 9.46 & 12.07 & 15.79 & 7.55 & 16.00 & 13.11 & 0.58 \\
Semgrep & 8.11 & 18.75 & 11.32 & 8.03 & 54.05 & 13.99 & 17.14 & 12.34 & 13.48 & 14.32 & 6.92 \\
AChecker & 42.86 & 56.25 & 48.65 & 54.55 & 8.11 & 14.12 & 30.00 & 0.00 & 0.00 & 10.00 & 0.15 \\
ConFuzzius & 26.09 & 37.50 & 30.77 & 13.33 & 5.41 & 7.69 & 11.54 & 0.00 & 8.70 & 6.74 & 0.42 \\
\midrule
ACTaint & 44.00 & 68.75 & 53.66 & 40.00 & 5.41 & 9.52 & 0.00 & 21.05 & 0.00 & 7.02 & 0.14 \\
GPTScan & 41.38 & 75.00 & 53.33 & 27.46 & 52.70 & 36.11 & 41.38 & 30.95 & 35.56 & 35.96 & 1.97 \\
GPTLens & 81.25 & 81.25 & 81.25 & 61.29 & 25.68 & 36.19 & 60.38 & 11.43 & 11.76 & 27.86 & 0.43 \\
Zero-shot & 25.00 & 56.25 & 34.62 & 27.78 & 67.57 & 39.37 & 33.04 & 53.52 & 35.29 & 40.62 & 2.50 \\
\midrule
\textbf{STAV} & 88.89 & \textbf{100.00} & \textbf{94.12} &
\textbf{89.86} & \textbf{83.78} & \textbf{86.71} &
\textbf{93.33} & \textbf{73.08} & \textbf{96.77} &
\textbf{87.73} & \textbf{0.96} \\
\bottomrule
\end{tabular*}
\caption{End-to-end function-level root-cause localization. CVE and DeFi use
audited vulnerable-function targets under a common scoring protocol. The three
category columns report DeFi F1, and Cat. Macro is their mean. Rep./Pkg. is the
number of function reports divided by the 72 eligible DeFi packages.}
\label{tab:main-results}
\end{table*}

\subsection{End-to-End Detection Effectiveness}

Table~\ref{tab:main-results} shows that conservative analyzers miss vulnerable
functions, while broad rules and direct prompting enlarge review sets. STAV
recovers all CVE anchors and leads every DeFi category. It detects 62 of 74
DeFi anchors (83.78\% Recall) and emits 69 function reports across 72 packages
(0.96 reports per package). Its gains across vulnerability families support
separating broad
transition registration from target-conditioned policy comparison.

\subsection{Independent Validation of Authorization Policies}

\begin{figure}[t]
\centering
\resizebox{0.98\columnwidth}{!}{\begin{tikzpicture}[x=0.052cm,y=0.58cm]
  \foreach \x in {0,20,40,60,80,100} {
    \draw[black!14,line width=0.35pt] (\x,-0.18) -- (\x,4.62);
    \node[font=\scriptsize,text=black!70,anchor=north] at (\x,-0.28) {\x};
  }
  \node[font=\scriptsize,text=black!75,anchor=north] at (50,-0.78)
    {Exact policy agreement (\%)};

  \filldraw[fill=black!22,draw=black!45,line width=0.35pt]
    (0,4.04) rectangle (21.7,4.56);
  \filldraw[fill=black!22,draw=black!45,line width=0.35pt]
    (0,3.04) rectangle (34.4,3.56);
  \filldraw[fill=black!22,draw=black!45,line width=0.35pt]
    (0,2.04) rectangle (45.6,2.56);
  \filldraw[fill=black!22,draw=black!45,line width=0.35pt]
    (0,1.04) rectangle (62.8,1.56);

  \filldraw[fill=black!76,draw=black!88,line width=0.4pt]
    (0,0.04) rectangle (94.4,0.56);

  \node[font=\scriptsize,anchor=east] at (-1.6,4.30) {Majority prior};
  \node[font=\scriptsize,anchor=east] at (-1.6,3.30) {Transition-class prior};
  \node[font=\scriptsize,anchor=east] at (-1.6,2.30) {Zero-shot};
  \node[font=\scriptsize,anchor=east] at (-1.6,1.30) {AEG one-shot};
  \node[font=\scriptsize\bfseries,anchor=east] at (-1.6,0.30)
    {STAV Policy Agent};

  \node[font=\scriptsize,anchor=west] at (23.0,4.30) {21.7};
  \node[font=\scriptsize,anchor=west] at (35.7,3.30) {34.4};
  \node[font=\scriptsize,anchor=west] at (46.9,2.30) {45.6};
  \node[font=\scriptsize,anchor=west] at (64.1,1.30) {62.8};
  \node[font=\scriptsize\bfseries,anchor=east,text=white] at (93.0,0.30)
    {94.4};
\end{tikzpicture}}
\caption{Exact policy agreement on PolicyAudit-180. Higher is better; values
are percentages.}
\label{fig:policy-agreement}
\end{figure}
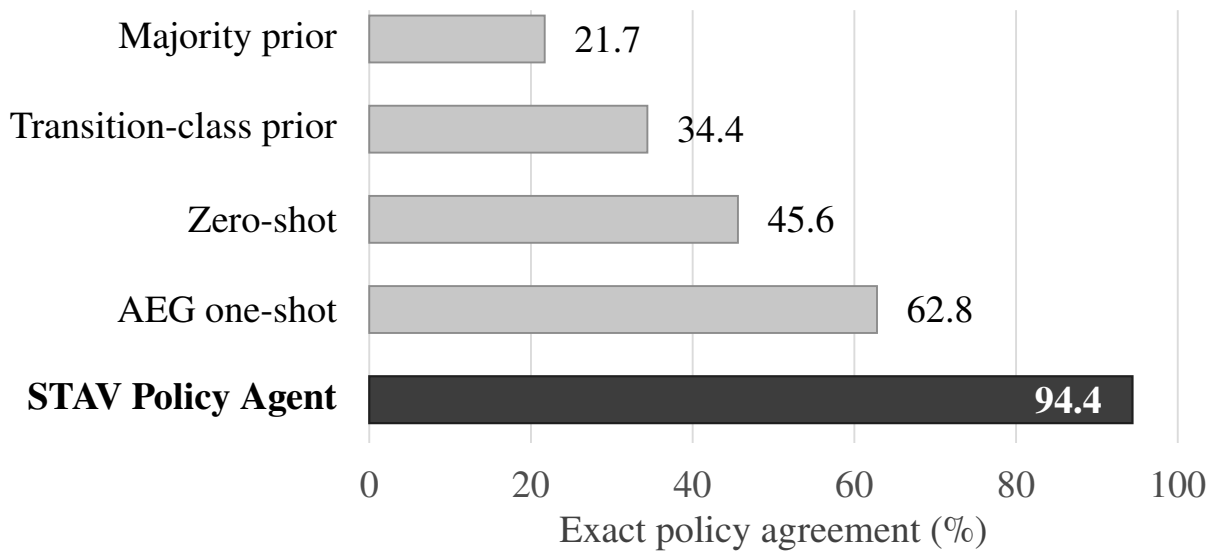

Figure~\ref{fig:policy-agreement} compares policies with specifications derived
from withheld evidence. Majority prior uses the corpus-majority tuple;
Transition-class prior conditions it on the target class. Zero-shot performs
one full-source inference, while AEG one-shot uses the target graph. With
iterative evidence inspection and checker-guided revision, STAV exactly matches
170 of 180 policies (94.4\%), exceeding AEG one-shot by 31.6 and Zero-shot by
48.8 percentage points.

\subsection{Verified Transaction Evidence}

The DeFi run yields 102 target-level records before function
consolidation.
Ninety-seven retain a target-matched witness (95.1\%); 92 carry SMT-backed
reachability evidence (90.2\%). All 92 were concretized and successfully
replayed in an EVM harness, executing the target and reproducing its effect.
Ten direct-entry diagnostics lack complete models and remain
\textsc{Unresolved}. An unresolved target yields no report, and each audited
vulnerable function without a correct report counts as one false negative.
Replay establishes executability, not policy correctness. Function-level scoring
yields 62 TP and 7 FP reports.

\subsection{Component Analysis}

\begin{table}[!t]
\centering
\small
\begin{tabular*}{\columnwidth}{@{\extracolsep{\fill}}lrrrr@{}}
\toprule
\textbf{Configuration} & \textbf{Precision} & \textbf{Recall} &
\textbf{F1} & \textbf{$\Delta$F1} \\
\midrule
\textbf{STAV} & 89.9 & 83.8 & 86.7 & -- \\
Flat source facts & 57.3 & 58.1 & 57.7 & \textcolor{DropRed}{-29.0} \\
Untyped policy & 20.3 & 79.7 & 32.3 & \textcolor{DropRed}{-54.4} \\
No execution feedback & 42.1 & 68.9 & 52.3 & \textcolor{DropRed}{-34.4} \\
No SMT validation & 38.2 & 89.2 & 53.4 & \textcolor{DropRed}{-33.3} \\
Deterministic BFS & 31.9 & 20.3 & 24.8 & \textcolor{DropRed}{-61.9} \\
\bottomrule
\end{tabular*}
\caption{Component interventions on DeFi. Precision, Recall, F1, and
$\Delta$F1 are percentages; $\Delta$F1 is measured against STAV.}
\label{tab:component-ablation}
\end{table}

Table~\ref{tab:component-ablation} reports distinct error signatures through
end-to-end F1. Flattening the AEG loses cross-function evidence; untyped
policies retain Recall but collapse Precision. Execution feedback repairs
rejected bindings, while SMT validation removes infeasible candidates.
Deterministic BFS locates state writers but rarely the target-specific binding
that makes a write useful. The graph expands relational evidence, the typed
policy constrains its interpretation, and symbolic execution enforces
feasibility.

\subsection{Efficiency}

The AEG reduces mean model-visible context from 8,420 to 624 tokens, a 92.6\%
reduction. STAV averages 4.1 model calls per target, 129.2 seconds per DeFi
package, and \$0.021 per package under the recorded pricing configuration.

\section{Conclusion}

In this paper, we present STAV, a framework that validates access-control
vulnerabilities through latent policy recovery and witness-guided state
exploration. Its AEG grounds policy induction in distributed authorization
evidence, while the Witness Agent converts execution blockers into
identity-consistent state preparation checked by symbolic execution. Across
real-world CVE and DeFi benchmarks, STAV
outperforms strong program-analysis and LLM-based baselines. Independent policy
audits, component interventions,
and witness records further show that STAV combines traceable authorization
conditions with SMT-backed reachability evidence and successful concrete EVM
replay for all reported SMT-backed findings at practical runtime and cost.

\section*{Acknowledgments}
This work was supported by the National Natural Science Foundation of China
under Grant 62272204.

\bibliography{stav_aaai2027}

@inproceedings{feist2019slither,
  author    = {Josselin Feist and Gustavo Grieco and Alex Groce},
  title     = {Slither: A Static Analysis Framework for Smart Contracts},
  booktitle = {Proceedings of the 2nd International Workshop on Emerging Trends in Software Engineering for Blockchain},
  pages     = {8--15},
  year      = {2019},
  doi       = {10.1109/WETSEB.2019.00008}
}

@misc{semgrep,
  author       = {{Semgrep, Inc.}},
  title        = {Semgrep},
  howpublished = {\url{https://semgrep.dev/}},
  note         = {Accessed: 2026-07-25},
  year         = {2026}
}

@article{sun2025mtvhunter,
  author    = {Guokai Sun and Yuan Zhuang and Shuo Zhang and Xiaoyu Feng and Zhenguang Liu and Liguo Zhang},
  title     = {MTVHunter: Smart Contracts Vulnerability Detection Based on Multi-Teacher Knowledge Translation},
  journal   = {Proceedings of the AAAI Conference on Artificial Intelligence},
  volume    = {39},
  number    = {14},
  pages     = {15169--15176},
  year      = {2025},
  doi       = {10.1609/aaai.v39i14.33664}
}

@article{lee2026bugsweeper,
  author    = {Uisang Lee and Changhoon Chung and Junmo Lee and Soo-Mook Moon},
  title     = {BugSweeper: Function-Level Detection of Smart Contract Vulnerabilities Using Graph Neural Networks},
  journal   = {Proceedings of the AAAI Conference on Artificial Intelligence},
  volume    = {40},
  number    = {1},
  pages     = {570--578},
  year      = {2026},
  doi       = {10.1609/aaai.v40i1.37021}
}

@inproceedings{zhou2023defi,
  author    = {Liyi Zhou and Xihan Xiong and Jens Ernstberger and Stefanos Chaliasos and Zhipeng Wang and Ye Wang and Kaihua Qin and Roger Wattenhofer and Dawn Song and Arthur Gervais},
  title     = {{SoK}: Decentralized Finance ({DeFi}) Attacks},
  booktitle = {Proceedings of the IEEE Symposium on Security and Privacy},
  pages     = {2444--2461},
  year      = {2023},
  doi       = {10.1109/SP46215.2023.10179435}
}

@inproceedings{smartian,
  author    = {Jaeseung Choi and Doyeon Kim and Soomin Kim and Gustavo Grieco and Alex Groce and Sang Kil Cha},
  title     = {{SMARTIAN}: Enhancing Smart Contract Fuzzing with Static and Dynamic Data-Flow Analyses},
  booktitle = {Proceedings of the 36th IEEE/ACM International Conference on Automated Software Engineering},
  pages     = {227--239},
  year      = {2021},
  doi       = {10.1109/ASE51524.2021.9678888}
}

@inproceedings{ethainter,
  author    = {Lexi Brent and Neville Grech and Sifis Lagouvardos and Bernhard Scholz and Yannis Smaragdakis},
  title     = {Ethainter: A Smart Contract Security Analyzer for Composite Vulnerabilities},
  booktitle = {Proceedings of the 41st ACM SIGPLAN Conference on Programming Language Design and Implementation},
  pages     = {454--469},
  year      = {2020},
  doi       = {10.1145/3385412.3385990}
}

@inproceedings{confuzzius,
  author    = {Christof Ferreira Torres and Antonio Ken Iannillo and Arthur Gervais and Radu State},
  title     = {{ConFuzzius}: A Data Dependency-Aware Hybrid Fuzzer for Smart Contracts},
  booktitle = {Proceedings of the IEEE European Symposium on Security and Privacy},
  pages     = {103--119},
  year      = {2021},
  doi       = {10.1109/EUROSP51992.2021.00018}
}

@inproceedings{sailfish,
  author    = {Priyanka Bose and Dipanjan Das and Yanju Chen and Yu Feng and Christopher Kruegel and Giovanni Vigna},
  title     = {{SAILFISH}: Vetting Smart Contract State-Inconsistency Bugs in Seconds},
  booktitle = {Proceedings of the IEEE Symposium on Security and Privacy},
  pages     = {161--178},
  year      = {2022},
  doi       = {10.1109/SP46214.2022.9833721}
}

@inproceedings{verx,
  author    = {Anton Permenev and Dimitar Dimitrov and Petar Tsankov and Dana Drachsler-Cohen and Martin Vechev},
  title     = {{VerX}: Safety Verification of Smart Contracts},
  booktitle = {Proceedings of the IEEE Symposium on Security and Privacy},
  pages     = {1661--1677},
  year      = {2020},
  doi       = {10.1109/SP40000.2020.00024}
}

@inproceedings{demystifying2023,
  author    = {Zhuo Zhang and Brian Zhang and Wen Xu and Zhiqiang Lin},
  title     = {Demystifying Exploitable Bugs in Smart Contracts},
  booktitle = {Proceedings of the IEEE/ACM 45th International Conference on Software Engineering},
  pages     = {615--627},
  year      = {2023},
  doi       = {10.1109/ICSE48619.2023.00061}
}

@inproceedings{spcon,
  author    = {Ye Liu and Yi Li and Shang-Wei Lin and Cyrille Artho},
  title     = {Finding Permission Bugs in Smart Contracts with Role Mining},
  booktitle = {Proceedings of the 31st ACM SIGSOFT International Symposium on Software Testing and Analysis},
  pages     = {716--727},
  year      = {2022},
  doi       = {10.1145/3533767.3534372}
}

@inproceedings{achecker,
  author    = {Asem Ghaleb and Julia Rubin and Karthik Pattabiraman},
  title     = {{AChecker}: Statically Detecting Smart Contract Access Control Vulnerabilities},
  booktitle = {Proceedings of the IEEE/ACM 45th International Conference on Software Engineering},
  pages     = {945--956},
  year      = {2023},
  doi       = {10.1109/ICSE48619.2023.00087}
}

@inproceedings{actaint,
  author    = {Huarui Lin and Zhipeng Gao and Jiachi Chen and Xiang Chen and Xiaohu Yang and Lingfeng Bao},
  title     = {{ACTaint}: Agent-Based Taint Analysis for Access Control Vulnerabilities in Smart Contracts},
  booktitle = {Proceedings of the 40th IEEE/ACM International Conference on Automated Software Engineering},
  pages     = {2555--2567},
  year      = {2025},
  doi       = {10.1109/ASE63991.2025.00210}
}

@inproceedings{actoolbench,
  author    = {Han Liu and Daoyuan Wu and Yuqiang Sun and Shuai Wang and Yang Liu},
  title     = {Have We Solved Access Control Vulnerability Detection in Smart Contracts? A Benchmark Study},
  booktitle = {Proceedings of the 40th IEEE/ACM International Conference on Automated Software Engineering},
  pages     = {1995--2007},
  year      = {2025},
  doi       = {10.1109/ASE63991.2025.00166}
}

@inproceedings{gptscan,
  author    = {Yuqiang Sun and Daoyuan Wu and Yue Xue and Han Liu and Haijun Wang and Zhengzi Xu and Xiaofei Xie and Yang Liu},
  title     = {{GPTScan}: Detecting Logic Vulnerabilities in Smart Contracts by Combining {GPT} with Program Analysis},
  booktitle = {Proceedings of the IEEE/ACM 46th International Conference on Software Engineering},
  articleno = {166},
  pages     = {1--13},
  year      = {2024},
  doi       = {10.1145/3597503.3639117}
}

@inproceedings{gptlens,
  author    = {Sihao Hu and Tiansheng Huang and Fatih {\.I}lhan and Selim Furkan Tekin and Ling Liu},
  title     = {Large Language Model-Powered Smart Contract Vulnerability Detection: New Perspectives},
  booktitle = {Proceedings of the 5th IEEE International Conference on Trust, Privacy and Security in Intelligent Systems and Applications},
  pages     = {297--306},
  year      = {2023},
  doi       = {10.1109/TPS-ISA58951.2023.00044}
}

@inproceedings{smartinv,
  author    = {Sally Junsong Wang and Kexin Pei and Junfeng Yang},
  title     = {{SmartInv}: Multimodal Learning for Smart Contract Invariant Inference},
  booktitle = {Proceedings of the IEEE Symposium on Security and Privacy},
  pages     = {2217--2235},
  year      = {2024},
  doi       = {10.1109/SP54263.2024.00126}
}

@inproceedings{iaudit,
  author    = {Wei Ma and Daoyuan Wu and Yuqiang Sun and Tianwen Wang and Shangqing Liu and Jian Zhang and Yue Xue and Yang Liu},
  title     = {Combining Fine-Tuning and {LLM}-Based Agents for Intuitive Smart Contract Auditing with Justifications},
  booktitle = {Proceedings of the IEEE/ACM 47th International Conference on Software Engineering},
  pages     = {1742--1754},
  year      = {2025},
  doi       = {10.1109/ICSE55347.2025.00027}
}

@inproceedings{propertygpt,
  author    = {Ye Liu and Yue Xue and Daoyuan Wu and Yuqiang Sun and Yi Li and Miaolei Shi and Yang Liu},
  title     = {{PropertyGPT}: {LLM}-driven Formal Verification of Smart Contracts through Retrieval-Augmented Property Generation},
  booktitle = {Proceedings of the Network and Distributed System Security Symposium},
  year      = {2025},
  doi       = {10.14722/ndss.2025.241357}
}

@article{chatgpt2025,
  author    = {Chong Chen and Jianzhong Su and Jiachi Chen and Yanlin Wang and Tingting Bi and Jianxing Yu and Yanli Wang and Xingwei Lin and Ting Chen and Zibin Zheng},
  title     = {When {ChatGPT} Meets Smart Contract Vulnerability Detection: How Far Are We?},
  journal   = {ACM Transactions on Software Engineering and Methodology},
  volume    = {34},
  number    = {4},
  articleno = {100},
  pages     = {1--30},
  year      = {2025},
  doi       = {10.1145/3702973}
}

@article{acfix,
  author    = {Lyuye Zhang and Kaixuan Li and Kairan Sun and Daoyuan Wu and Ye Liu and Haoye Tian and Yang Liu},
  title     = {{ACFix}: Guiding {LLMs} With Mined Common {RBAC} Practices for Context-Aware Repair of Access Control Vulnerabilities in Smart Contracts},
  journal   = {IEEE Transactions on Software Engineering},
  volume    = {51},
  number    = {9},
  pages     = {2512--2532},
  year      = {2025},
  doi       = {10.1109/TSE.2025.3590108}
}

@inproceedings{prettysmart,
  author    = {Zhijie Zhong and Zibin Zheng and Hong-Ning Dai and Qing Xue and Junjia Chen and Yuhong Nan},
  title     = {{PrettySmart}: Detecting Permission Re-delegation Vulnerability for Token Behaviors in Smart Contracts},
  booktitle = {Proceedings of the IEEE/ACM 46th International Conference on Software Engineering},
  articleno = {168},
  pages     = {1--12},
  year      = {2024},
  doi       = {10.1145/3597503.3639140}
}

@inproceedings{zepscope,
  author    = {Han Liu and Daoyuan Wu and Yuqiang Sun and Haijun Wang and Kaixuan Li and Yang Liu and Yixiang Chen},
  title     = {Using My Functions Should Follow My Checks: Understanding and Detecting Insecure {OpenZeppelin} Code in Smart Contracts},
  booktitle = {33rd USENIX Security Symposium},
  pages     = {3585--3601},
  year      = {2024},
  url       = {https://www.usenix.org/conference/usenixsecurity24/presentation/liu-han}
}

@inproceedings{avverifier,
  author    = {Tianle Sun and Ningyu He and Jiang Xiao and Yinliang Yue and Xiapu Luo and Haoyu Wang},
  title     = {All Your Tokens are Belong to Us: Demystifying Address Verification Vulnerabilities in Solidity Smart Contracts},
  booktitle = {33rd USENIX Security Symposium},
  pages     = {3567--3584},
  year      = {2024},
  url       = {https://www.usenix.org/conference/usenixsecurity24/presentation/sun-tianle}
}

@inproceedings{sendner2024scanners,
  author    = {Christoph Sendner and Lukas Petzi and Jasper Stang and Alexandra Dmitrienko},
  title     = {Large-Scale Study of Vulnerability Scanners for {Ethereum} Smart Contracts},
  booktitle = {Proceedings of the IEEE Symposium on Security and Privacy},
  pages     = {2273--2290},
  year      = {2024},
  doi       = {10.1109/SP54263.2024.00230}
}

@article{llm_smartaudit,
  author  = {Zhiyuan Wei and Jing Sun and Yuqiang Sun and Ye Liu and Daoyuan Wu and Zijian Zhang and Xianhao Zhang and Meng Li and Yang Liu and Chunmiao Li and Mingchao Wan and Jin Dong and Liehuang Zhu},
  title   = {Advanced Smart Contract Vulnerability Detection via {LLM}-Powered Multi-Agent Systems},
  journal = {IEEE Transactions on Software Engineering},
  volume  = {51},
  number  = {10},
  pages   = {2830--2846},
  year    = {2025},
  doi     = {10.1109/TSE.2025.3597319}
}

@inproceedings{promfuzz,
  author    = {Xingshuang Lin and Qinge Xie and Binbin Zhao and Yuan Tian and Saman Zonouz and Na Ruan and Jiliang Li and Raheem Beyah and Shouling Ji},
  title     = {{PromFuzz}: Leveraging {LLM}-Driven and Bug-Oriented Composite Analysis for Detecting Functional Bugs in Smart Contracts},
  booktitle = {Proceedings of the 40th IEEE/ACM International Conference on Automated Software Engineering},
  pages     = {1044--1056},
  year      = {2025},
  doi       = {10.1109/ASE63991.2025.00091}
}

@inproceedings{sael,
  author    = {Lei Yu and Shiqi Cheng and Zhirong Huang and Jingyuan Zhang and Chenjie Shen and Junyi Lu and Li Yang and Fengjun Zhang and Jiajia Ma},
  title     = {{SAEL}: Leveraging Large Language Models with Adaptive Mixture-of-Experts for Smart Contract Vulnerability Detection},
  booktitle = {Proceedings of the 41st IEEE International Conference on Software Maintenance and Evolution},
  pages     = {61--72},
  year      = {2025},
  doi       = {10.1109/ICSME64153.2025.00016}
}

@inproceedings{demystifying_oz2025,
  author    = {Han Liu and Daoyuan Wu and Yuqiang Sun and Shuai Wang and Yang Liu and Yixiang Chen},
  title     = {Demystifying {OpenZeppelin}'s Own Vulnerabilities and Analyzing Their Propagation in Smart Contracts},
  booktitle = {Proceedings of the 40th IEEE/ACM International Conference on Automated Software Engineering},
  pages     = {945--957},
  year      = {2025},
  doi       = {10.1109/ASE63991.2025.00083}
}

@article{v2e,
  author  = {Jingwen Zhang and Yuhong Nan and Kaiwen Ning and Mingxi Ye and Wei Li and Yuming Xiao and Yuming Feng and Weizhe Zhang and Zibin Zheng},
  title   = {{V2E}: Validating Smart Contract Vulnerabilities through Profit-Driven Exploit Generation and Execution},
  journal = {Proceedings of the ACM on Software Engineering},
  volume  = {3},
  number  = {FSE},
  pages   = {2259--2281},
  year    = {2026},
  doi     = {10.1145/3808108}
}

@misc{owasp2026,
  author       = {{OWASP Foundation}},
  title        = {{OWASP Smart Contract Top 10 2026: Data Sources}},
  howpublished = {\url{https://scs.owasp.org/sctop10/data-sources/}},
  note         = {Accessed: 2026-07-18},
  year         = {2026}
}

@misc{nvd_cve_2020_17753,
  author       = {{National Institute of Standards and Technology}},
  title        = {{CVE-2020-17753 Detail}},
  howpublished = {National Vulnerability Database},
  url          = {https://nvd.nist.gov/vuln/detail/CVE-2020-17753},
  note         = {Published: 2021-06-24; accessed: 2026-07-28},
  year         = {2021}
}

@inproceedings{z3,
  author    = {Leonardo de Moura and Nikolaj Bj{\o}rner},
  title     = {{Z3}: An Efficient {SMT} Solver},
  booktitle = {Proceedings of the 14th International Conference on Tools and Algorithms for the Construction and Analysis of Systems},
  pages     = {337--340},
  year      = {2008},
  doi       = {10.1007/978-3-540-78800-3_24}
}

\end{document}


\maketitle

This supplement formalizes latent-policy recovery, defines the witness-guided state-exploration
interface, records the scoring protocol, and gives complete measurement tables.
Evidence counts follow the target-transition convention from the main paper,
whereas detection counts follow the function-level scoring rule. Stable
identifiers link each retained record to the corresponding artifact. Target-level
evidence records are not additional Precision/Recall outputs unless they pass
the final root-cause function-report boundary defined in Appendix~C.

\paragraph{Supplement map.}
Appendix~A and Appendix~B.4--B.5 support the AEG-grounded policy-recovery
claim through target-view construction, policy templates, prompt contracts, and
acceptance checks. Appendix~B.1--B.3 and Appendix~C define the comparable
evaluation protocol. Appendix~D.1--D.2 gives the complete detection counts,
Appendix~D.6 and Appendix~F.2 give the raw PolicyAudit counts,
Appendix~A.5--A.7 define the solver and reached-state checks,
Appendix~D.3 reports aggregate SMT and concrete EVM replay results, and
Appendix~E illustrates the replay artifact chain. Appendix~D.4--D.7 and
Appendix~F.4 provide the component and efficiency evidence. Appendix~D.8
breaks down the DeFi results by transaction length and function-level outcome.

Appendix~A gives the AEG extraction and target-closure procedures, finite action
interface, agent pseudocode, transaction semantics, and SMT encoding.
Appendix~B records the configuration, artifact protocol, output schemas, and
prompt contracts. Appendix~C defines datasets and scoring. Appendix~D reports
complete results and intervention measurements. Appendix~E gives detailed
replay evidence for the motivating CVE as a representative case. Appendix~F
states scope and validity boundaries without changing the main scoring
protocol.

\section{Appendix A. Formal Evidence Model}
\label{app:formal}

This appendix specifies the records and deterministic environment that connect
STAV's two core products. The AEG organizes distributed source evidence from
which the Policy Agent recovers a latent authorization policy. Guided by the
accepted policy, the Witness Agent incrementally explores target-reaching
transaction prefixes. Symbolic execution applies one proposed transaction to
the current prefix and returns a source-linked state update or conflict. The
authorization decision is evaluated on the reached target execution.
Algorithm~\ref{alg:stav-analysis-supp} summarizes this process before the
subsequent subsections detail its records and execution semantics.

\begin{algorithm}[t]
\caption{STAV analysis}
\label{alg:stav-analysis-supp}
\footnotesize
\begin{algorithmic}[1]
\Require target $t$, evidence graph $G$, action catalog $C_t$
\Statex \hspace{\algorithmicindent} policy budget $B_p$
\Ensure \textsc{Violation}, \textsc{Nonviolation}, or \textsc{Unresolved}
\State $V\gets\Call{LocalView}{G,t}$; $\mu\gets\varnothing$
\Statex \textit{Policy Agent}
\For{$r=1$ to $B_p$}
  \State $(P,u)\gets\Call{PolicyAgent}{V,\mu}$
  \If{$u=\Call{Inspect}{e}$}
    \State $z\gets\Call{Retrieve}{G,e}$
    \State $V\gets V\cup z$; $\mu\gets\mu\cup\{z\}$
  \ElsIf{$u=\Call{SubmitPolicy}{H}$}
    \State $z\gets\Call{Ground}{H,V}$
    \If{$z=\Call{Accept}{\widehat{H}_t}$}
      \State \textbf{break}
    \EndIf
    \State $\mu\gets\mu\cup\{z\}$
  \EndIf
\EndFor
\If{no policy is accepted}
  \State \Return \textsc{Unresolved}
\EndIf
\If{$\widehat{H}_t.\mathsf{mode}=\mathsf{public\mbox{-}safe}$}
  \State \Return \textsc{Nonviolation}
\EndIf
\Statex \textit{Witness Agent}
\State $\Psi\gets\Call{Init}{t}$; $\omega\gets\langle\rangle$
\State $\mu\gets\mu\cup\{\widehat{H}_t\}$
\State $u\gets\Call{TryTarget}{\theta_0}$
\For{$r=1,2,\ldots$}
  \If{$r>1$}
    \State $(P,u)\gets\Call{WitnessAgent}{V,\widehat{H}_t,C_t,\omega,\mu}$
  \EndIf
  \If{$u=\Call{ApplyTx}{c,\theta}$}
    \State $z\gets\Call{Execute}{\Psi,c,\theta}$
    \If{$z=\Call{StateUpdate}{\Psi'}$}
      \State $\Psi\gets\Psi'$; $\omega\gets\omega\circ c$
    \EndIf
    \State $\mu\gets\mu\cup\{z\}$
  \ElsIf{$u=\Call{TryTarget}{\theta}$}
    \State $z\gets\Call{CheckTarget}{\Psi,t,\widehat{H}_t,\theta}$
    \If{$z=\Call{TargetViolating}{M}$}
      \State \Return $\Call{Violation}{\widehat{H}_t,\omega\circ t,M}$
    \EndIf
    \State $\mu\gets\mu\cup\{z\}$
  \ElsIf{$u=\Call{Backtrack}{j}$}
    \State $(\Psi,\omega)\gets\Call{Restore}{j}$
  \EndIf
\EndFor
\end{algorithmic}
\end{algorithm}

\subsection{A.1 Source-Level Transition Extraction}

We process implemented leaf contracts through Slither IR. The runtime action
set contains implemented, non-read-only post-deployment entries. Constructor-only
anchors are excluded by dataset curation. Sensitive storage classes include
asset, authorization, configuration, oracle, execution logic, governance, user
position, cross-chain, lifecycle. Variables outside these classes are marked
non-sensitive. A write to a sensitive variable yields a state transition. A
summarized external operation yields an effect transition.

A transition record stores a stable identifier and its externally visible entry.
It also stores the inducing function, internal call path, operation kind,
affected object, source mapping, path condition. For an implemented internal
call, we extract the callee's sensitive transitions and lift them to the
external entry. Recoverable actual-to-formal bindings are substituted during
this step. We deduplicate records by the tuple of entry, operation, target,
source mapping, inducing function, path-condition signature.

For each transition record, the path condition collector retains a compact
source-level entry-to-transition obligation. The record includes function
modifiers plus encountered branch predicates. It also includes recognized
\code{require} and \code{assert} conditions. A false CFG branch negates its
predicate. Source-distinct transition records preserve alternative targets and
their corresponding obligations.

\subsection{A.2 Authorization Evidence Graph}

We construct a contract-level Authorization Evidence Graph
$G_{\mathsf{AEG}}=(V_F\uplus V_S\uplus V_T,E_{\mathsf{base}})$.
Table~\ref{tab:aeg-schema} lists its node types and base relations. State nodes
represent persistent variables. Indexed storage expressions remain attached to
transition records.

\begin{table*}[t]
\centering
{\fulltablefont
\setlength{\tabcolsep}{3pt}
\begin{tabularx}{\textwidth}{@{}>{\bfseries}L{0.13\textwidth} L{0.20\textwidth} Y Y@{}}
\toprule
\tablehead
Element & Direction or identifier & Construction rule & Interpretation \\
\midrule
Function node & \path{func:contract.function} & Every implemented function & Program entity and action owner \\
State node & \code{state:variable} & Sensitive variables only & Variable-level persistent state \\
Transition node & \path{transition:id} & One per sensitive transition & Source-distinct state change or external effect \\
\addlinespace
\relname{Call} & Function $\rightarrow$ Function & Implemented internal call IR & Static internal call \\
\relname{Read} & Function $\rightarrow$ State & Function reads sensitive state & Variable-level read \\
\relname{Write} & Function $\rightarrow$ State & Sensitive state write transition & Persistent write with transition ID \\
\relname{Effect} & Function $\rightarrow$ Transition & Sensitive transition record & Exact targetable state change or external operation \\
\bottomrule
\end{tabularx}}
\caption{AEG nodes and base relations. The base edge set contains only
\relname{Call}, \relname{Read}, \relname{Write}, \relname{Effect}.}
\label{tab:aeg-schema}
\end{table*}

Typed records store principal information. Graph nodes represent functions,
persistent state, and sensitive transitions. Targets use transition records.
Path conditions use action-linked records. Object bindings and observed
authorization use target-linked records.
Table~\ref{tab:aeg-records} gives their stored fields.

\begin{table}[t]
\centering
{\halftablefont
\setlength{\tabcolsep}{3pt}
\begin{tabularx}{\columnwidth}{@{}>{\bfseries}L{0.28\columnwidth} Y@{}}
\toprule
\tablehead
Record & Stored fields \\
\midrule
Principal & typed family, actor expression, source location \\
Target & transition identifier, entry, operation, object, source location \\
Path & action identifier, branch predicates, checked conditions \\
Observed authorization & target identifier, principal family, predicate, source location \\
Object binding & target identifier, caller relation, affected object \\
\bottomrule
\end{tabularx}}
\caption{Typed records attached to a target-specific view.}
\label{tab:aeg-records}
\end{table}

We derive a function-to-function \relname{Enables} relation when a producer
writes sensitive state used by a consumer condition. Approval flow gives a
second construction rule. A persistent resource effect gives a third rule when
it can prepare a protocol effect. \relname{Enables} is a planning relation
outside $E_{\mathsf{base}}$. Each derived relation retains its source evidence.

For a target record $t$, we construct a view $\mathcal V_t$ containing the local
AEG neighborhood. The view also contains the target record and its path records.
Observed authorization records and the derived \relname{Enables} relations are
attached to the same view. The planner queries incoming \relname{Enables}
relations. Public writers of state referenced by the target condition provide
fallback actions.

\noindent\Call{ExtractLift}{} recursively lifts transitions from implemented
callees. It substitutes recoverable argument bindings and returns a deduplicated
set. \Call{BaseRel}{} constructs the four base relations.
\Call{TargetRecords}{} registers selected transition identifiers as records.
\Call{Enables}{} derives producer-to-consumer planning relations.

In the end-to-end detection runs, $\Gamma$ is generated automatically from the
source-distinct sensitive transition identifiers extracted from $T$; benchmark
anchors are used only later for scoring. In PolicyAudit, the audit manifest
supplies target identifiers to isolate policy inference from target discovery.

\begin{algorithm}[t]
\caption{Contract-level AEG construction}
\label{alg:aeg}
\begin{algorithmic}[1]
\Require contract $C$, runtime functions $F$, candidate target IDs $\Gamma$
\Ensure AEG $G$, transitions $T$, target records $R_T$
\Statex \hspace{\algorithmicindent} action map $\mathcal{A}$, derived relation $E_{\mathsf{en}}$
\State $\kappa\gets\Call{Classify}{\mathsf{Storage}(C)}$
\State $T\gets\varnothing$; $\mathcal{A}\gets\varnothing$
\For{$f\in F$}
  \State $T_f\gets\Call{ExtractLift}{C,f,\kappa}$
  \State $T\gets T\cup T_f$
  \If{$\mathsf{Callable}(f)\land T_f\neq\varnothing$}
    \State $\mathcal{A}[f]\gets\Call{Action}{f,T_f}$
  \EndIf
\EndFor
\State $V\gets\Call{Nodes}{C,\kappa,T,\mathcal{A}}$
\State $E_{\mathsf{base}}\gets\Call{BaseRel}{C,\kappa,T,\mathcal{A}}$
\State $G\gets(V_F\uplus V_S\uplus V_T,E_{\mathsf{base}})$
\State $R_T\gets\Call{TargetRecords}{\Gamma,T}$
\State $E_{\mathsf{en}}\gets\Call{Enables}{G,\mathcal{A},T,\kappa}$
\State \Return $(G,T,R_T,\mathcal{A},E_{\mathsf{en}})$
\end{algorithmic}
\end{algorithm}

Algorithm~\ref{alg:target-closure} states the target-closure procedure used to
form the bounded view supplied to the Policy Agent and Witness Agent.
\Call{TargetPath}{} returns the
implemented entry-to-transition call slice. \Call{ConditionState}{} extracts
persistent facts read by conditions on that slice. \Call{PublicProducers}{}
adds callable functions with source-derived writes or approval effects over
those facts. The final bounded closure retains only registered entities and
relations, yielding a finite action space grounded in extracted program
elements.

\begin{algorithm}[t]
\caption{Target-conditioned AEG closure}
\label{alg:target-closure}
\begin{algorithmic}[1]
\Require AEG $G$, target record $t$, action map $\mathcal A$, derived relations $E_{\mathsf{en}}$
\Statex \hspace{\algorithmicindent} closure depth $d$, record budget $B_V$
\Ensure target view $\mathcal V_t$
\State $F_t\gets\Call{TargetPath}{G,t}$
\State $S_t\gets\Call{ConditionState}{G,F_t,t}$
\State $P_t\gets\Call{PublicProducers}{G,S_t,\mathcal A,E_{\mathsf{en}}}$
\State $X_t\gets\Call{RelatedEffects}{G,F_t\cup P_t,t}$
\State $R_t\gets\Call{AttachedRecords}{t,F_t\cup P_t,S_t,X_t}$
\State $U_t\gets\{t\}\cup F_t\cup S_t\cup P_t\cup X_t\cup R_t$
\State $U_t\gets\Call{BoundedClosure}{G,U_t,d,B_V}$
\State $E_t\gets\Call{InducedRegisteredRelations}{G,U_t}$
\State $E_t\gets E_t\cup\{e\in E_{\mathsf{en}}\mid\mathsf{ends}(e)\subseteq U_t\}$
\State \Return $\mathcal V_t=(U_t,E_t)$
\end{algorithmic}
\end{algorithm}

\subsection{A.3 Typed Authorization Records}

For each sensitive transition, we first derive a rule-based policy prior and
observed authorization relations. The evidence covers authorization modifiers
plus sender comparisons. Role predicates and object approval checks are also
recorded. Signature quorum checks and upgrade authorization hooks complete the
record. We batch learned policy proposals at function granularity so that
sibling transitions share one bounded source context.

Each proposal is keyed by the exact transition identifier and has the finite
form
\begin{equation}
\widetilde H_t=\langle m_t,p_t,\rho_t,s_t,J_t\rangle,
\label{eq:typed-policy-supp}
\end{equation}
where $m_t$ is \emph{restricted}, \emph{public-safe}, or
\emph{defer}; $p_t$ identifies the expected caller or typed principal family;
$\rho_t$ names the authorization relation; $s_t$ records global or
object-specific scope; and $J_t$ contains the supporting registered evidence
identifiers.

Principal families use typed namespaces such as \code{privileged:owner_or_admin},
\code{object:owner_or_approved}, and \code{component:trusted_target}. The
operation and affected target are copied from the registered transition rather
than generated by the model.

\begin{table}[t]
\centering
{\halftablefont
\setlength{\tabcolsep}{3pt}
\begin{tabularx}{\columnwidth}{@{}>{\bfseries}L{0.25\columnwidth} Y@{}}
\toprule
\tablehead
Paper role & Implementation field and validation \\
\midrule
Mode & \code{policy_mode}; restricted; public-safe; defer \\
Expected caller & \code{expected_authority}; typed family and conflict gates \\
Relation & \code{authorization_relation}; compatibility with the target checked \\
Scope & \code{resource_scope}; global or object-specific, with grounded caller/object binding \\
Support & source evidence plus confidence and reason with identifier validation \\
Observed authorization & authorization extracted from the expanded entry and internal callees \\
\bottomrule
\end{tabularx}}
\caption{Mapping from the conceptual policy record to active fields.}
\label{tab:policy-map}
\end{table}

\begin{table}[t]
\centering
{\halftablefont
\setlength{\tabcolsep}{3pt}
\begin{tabularx}{\columnwidth}{@{}>{\bfseries}L{0.29\columnwidth} Y@{}}
\toprule
\tablehead
Policy template & Compiled authorization predicate or result \\
\midrule
Owner/admin & $c_t=\mathsf{Owner}(\Sigma_t^{-})\lor
\mathsf{HasRole}(\mathsf{admin},c_t)$ \\
Role member & $\mathsf{HasRole}(r_t,c_t)$ \\
Owner/approved & $c_t=\mathsf{Owner}(\Sigma_t^{-},o_t)\lor
\mathsf{Approved}(\Sigma_t^{-},o_t,c_t)$ \\
Trusted component & $\mathsf{TrustedComponent}(\Sigma_t^{-},c_t)$ \\
Caller-is-subject & $c_t=\mathsf{Subject}(o_t,\kappa_t)$ \\
Unsupported or mixed & \textsc{Revise} or \textsc{Defer} \\
\bottomrule
\end{tabularx}}
\caption{Deterministic compilation of supported policy templates.}
\label{tab:policy-templates}
\end{table}

\begin{equation}
\begin{aligned}
A ::= {}& \top \mid c=t_p \mid \mathsf{HasRole}(\Sigma,r,c)\\
&\mid \mathsf{Owns}(\Sigma,c,o)
\mid \mathsf{Approved}(\Sigma,c,o)\\
&\mid \mathsf{Trusted}(\Sigma,c)
\mid c=\mathsf{Subject}(o,\kappa)\\
&\mid A\land A \mid A\lor A .
\end{aligned}
\label{eq:policy-template-grammar}
\end{equation}
Normalization produces a typed expression tree, preserving the pairing and
Boolean composition of principals, relations, and scopes.

Only proposals keyed by an input transition identifier are considered. Unknown
identifiers are ignored. A structural gate checks compatibility with the
operation class, confidence, and supporting evidence. An object-scoped update
also requires grounded object semantics. A proposal withheld by these checks
remains outside witness search. A required relation must match the operation,
target, and principal family. A deterministic caller-to-object binding can
discharge an object-scoped requirement. Authorization evidence is aggregated
over the expanded entry and implemented callees. Reachability checks path
consistency separately. The checker also lowers the normalized tuple through
the constructors in Equation~\ref{eq:policy-template-grammar}. Successful
lowering is required for \textsc{Accept}.

Grounding and lowering return a typed result
$d_r\in\{\mathsf{accept},\mathsf{revise},\mathsf{defer}\}$. A revision result
contains structured feedback
$F_r=\langle\mathsf{fields},\mathsf{missing},\mathsf{conflicts},
\mathsf{allowedFixes}\rangle$. The Policy Agent's action space consists of
citing records already present in $\mathcal V_t$, revising rejected fields, or
deferring. Accepted sibling targets are removed from the pending batch and
remain immutable during subsequent revisions. A defer outcome
resolves to the deterministic prior only when that prior is itself grounded;
an ungrounded defer outcome remains \emph{Unresolved}. Witness search receives
accepted grounded policies.

Algorithm~\ref{alg:policy-ground-accept} is the policy-side interaction
contract. \Call{RegisterPolicy}{} stores a canonical, content-addressed record
of the accepted hypothesis together with its lowered template
$T_t=\langle A_t^\star,R_t\rangle$. The record includes the mode, principal,
relation, object scope, required program terms, and evidence identifiers. Its
identifier is checked on every witness round. Neither reachability results nor
witness-agent messages may revise this record.

\begin{algorithm}[t]
\caption{Evidence-grounded policy revision and acceptance}
\label{alg:policy-ground-accept}
\begin{algorithmic}[1]
\Require target $t$, view $\mathcal V_t$, grounded rule prior $H_t^0$, budget $R_H$
\Ensure accepted policy $\widehat H_t$; or \textsc{Unresolved}
\State $\widetilde H_t^{1}\gets\Call{ProposePolicy}{t,\mathcal V_t,H_t^0}$
\For{$r=1$ to $R_H$}
  \State $(d_r,F_r,T_r)\gets
    \Call{GroundAndLower}{t,\widetilde H_t^{r},\mathcal V_t}$
  \If{$d_r=\mathsf{accept}$}
    \State $\widehat H_t\gets
      \Call{RegisterPolicy}{\widetilde H_t^{r},T_r,t}$
    \State \Return $\widehat H_t$
  \ElsIf{$d_r=\mathsf{defer}$}
    \State $(d_0,F_0,T_0)\gets
      \Call{GroundAndLower}{t,H_t^0,\mathcal V_t}$
    \If{$d_0=\mathsf{accept}$}
      \State $\widehat H_t\gets\Call{RegisterPolicy}{H_t^0,T_0,t}$
      \State \Return $\widehat H_t$
    \Else
      \State \Return \textsc{Unresolved}
    \EndIf
  \ElsIf{$r<R_H$}
    \State $\widetilde H_t^{r+1}\gets
      \Call{RevisePolicy}{\widetilde H_t^{r},F_r,\mathcal V_t}$
  \Else
    \State \Return \textsc{Unresolved}
  \EndIf
\EndFor
\State \Return \textsc{Unresolved}
\end{algorithmic}
\end{algorithm}

\subsection{A.4 Action Catalog and Witness-Guided State Exploration}

Table~\ref{tab:agent-actions-supp} gives the finite command interface removed
from the main paper. The agents may inspect or propose registered objects, but
only the deterministic environment retrieves evidence, changes symbolic state,
or accepts a terminal result.

\begin{table}[t]
\centering
{\scriptsize
\setlength{\tabcolsep}{2pt}
\renewcommand{\arraystretch}{1.08}
\begin{tabularx}{\columnwidth}{@{}>{\bfseries}L{0.14\columnwidth} L{0.37\columnwidth} Y@{}}
\toprule
\tablehead
Agent & Command & Deterministic effect \\
\midrule
Policy & \code{INSPECT(e)} & Reveal one registered record and its related evidence \\
Policy & \code{SUBMIT_POLICY(H)} & Ground a complete policy proposal against the AEG \\
Witness & \code{TRY_TARGET(theta)} & Test the target under the accepted prefix and bindings \\
Witness & \code{APPLY_TX(c,theta)} & Symbolically execute one registered source transaction \\
Witness & \code{BACKTRACK(j)} & Restore a previously accepted transaction prefix \\
\bottomrule
\end{tabularx}}
\caption{Finite action interface for the Policy Agent and Witness Agent. Here,
$e$ is a source record, $H$ is a policy proposal, $c$ is a catalog function,
$\theta$ assigns callers and arguments, and $j$ identifies an accepted prefix.}
\label{tab:agent-actions-supp}
\end{table}

We lift each eligible public or external entry with at least one transition into
an action summary. The internal action stores function identity and visibility.
It records payable status plus parameters. Symbolic input roles and accumulated
preconditions remain attached to the action. Sensitive effects use transition
records. Observed authorization retains its source evidence. The planner sees a
smaller fragment containing the function name and compact preconditions. It also
receives effect summaries plus caller class. Visibility, payable status,
parameters complete the fragment.

The catalog is the witness agent's complete transaction vocabulary. Catalog
validation retains only extracted public or external actions that an
attacker-controlled caller may invoke. Direct incoming \relname{Enables}
relations define the primary \emph{may-enable} set; writers of
target-condition state provide a secondary source. Membership in either set is
treated as structural relevance. Symbolic validation subsequently establishes
whether an action removes the blocker for the required caller and resource.
Argument hints remain separate from solver-facing clauses. The action space is
restricted to registered functions, while storage updates, the accepted policy,
and the adversarial principal remain controlled by the execution state.

The Witness Agent uses a schema-validated proposal interface over this finite
vocabulary. Before choosing an atomic command, it forms the full audit
record
$q_r^{\mathrm{audit}}=\langle b_r,g_r,a_r,\theta_r,E_r\rangle$: $b_r$ is the source-linked
predicate blocking the target, $g_r$ is the state subgoal inferred from that
predicate, $a_r$ is the hypothesized causal producer, $\theta_r$ records the
caller, resource, and argument equalities that must persist across
transactions, and $E_r$ cites supporting AEG records. This mapping is the
model-dependent part of witness construction. Neither the inferred subgoal nor
the proposed causal link is trusted as an execution fact.
The main paper writes the concrete-transaction projection
$q_r=\langle g_r,\tau_r\rangle$, where
$\tau_r=\bar\tau_{f_r}[\theta_r]$ instantiates the source function selected by
$a_r$. The full audit record additionally stores the incoming execution
observation $b_r$, the catalog action identifier, and provenance $E_r$.

Witness search maintains
$S_r=\langle\omega_r,\Psi_r,\theta_r,o_{\leq r}\rangle$, where $\omega_r$ is
the accepted transaction prefix, $\Psi_r$ its symbolic state, $\theta_r$ the
current non-principal bindings, and $o_{\leq r}$ the structured observations.
In each round the agent returns exactly one interface command:
\begin{equation}
u_r\in\{\mathsf{apply}(a,\theta),
\mathsf{attemptTarget}(\theta),\mathsf{backtrack}\}.
\label{eq:atomic-action-supp}
\end{equation}
where $u_r$ is the command selected in round $r$; $a\in\mathcal A_t$ is a
registered catalog action; and $\theta$ is its current binding. The command
$\mathsf{attemptTarget}$ refers to the registered target $t$. Binding revision
is expressed in the next proposal's $\theta$; $\mathsf{stop}$ is a terminal
status produced by decision logic, not an agent command.

The model retains preceding observations as reasoning context, but submits only
one action conditioned on the currently reached state. \Call{Gateway}{} resolves
actions to the catalog and checks provenance, availability, dependency, and
binding consistency before the symbolic state changes. Symbolic execution then
determines whether the registered action is feasible and whether its concrete
effect discharges the proposed blocker. The gateway establishes these two
properties and rejects commands that fail provenance, availability, dependency,
or binding checks. The accepted prefix grows with the state preparation
required by the target.

The environment maps solver outcomes to normalized, source-linked execution
feedback. A blocked target attempt reports the source predicate that failed;
the model translates that predicate into the next state subgoal. An
accepted action reports target-relevant state deltas. A rejected action reports
a guard, identity, object, path, or unsupported-semantics conflict. An invalid
action or UNSAT extension leaves both $\omega_r$ and $\Psi_r$ unchanged.
\Call{Backtrack}{} removes exactly the last committed action and restores its
preceding symbolic context. A later proposal may change registered arguments or
object bindings through its $\theta$, but not the policy or adversarial
principal.

For compactness, \Call{ExecuteOne}{} implements the command-specific cases
defined above and returns one normalized status. Let
$\mathcal Z_c=\{\mathsf{commit},\mathsf{conflict},
\mathsf{reachableAuthorized}\}$ denote statuses that continue search; only
$\mathsf{commit}$ may extend the accepted prefix.

\begin{algorithm}[t]
\caption{Feedback-guided one-action Witness Agent search}
\label{alg:plan-validate}
\begin{algorithmic}[1]
\Require target $t$, accepted restricted policy $\widehat H_t$, view $\mathcal V_t$
\Statex \hspace{\algorithmicindent} catalog $\mathcal A_t$
\Ensure decision $y$, witness $w$, execution record $R$; or \textsc{Unresolved}
\If{$\neg\Call{GroundedAccepted}{\widehat H_t,t,\mathcal V_t}$}
  \State \Return \textsc{Unresolved}
\EndIf
\If{$\neg\Call{TemplateAvailable}{\widehat H_t}$}
  \State \Return \textsc{Unresolved}
\EndIf
\State $S_0\gets\langle\epsilon,\Call{Init}{t},\varnothing,\mathsf{start}\rangle$
\State $u_0\gets\mathsf{attemptTarget}(\theta_0)$
\For{$j=0,1,\ldots$}
  \If{$\neg\Call{SamePolicyHash}{\widehat H_t,S_j}$}
    \State \Return \textsc{Unresolved}
  \EndIf
  \If{$j>0$}
    \State $u_j\gets\Call{ChooseOne}{t,\widehat H_t,\mathcal V_t,\mathcal A_t,S_j}$
  \EndIf
  \State $(\gamma_j,F_j)\gets\Call{Gateway}{u_j,\mathcal A_t,S_j}$
  \If{$\gamma_j=\mathsf{reject}$}
    \State $S_{j+1}\gets\Call{Observe}{S_j,F_j}$; \textbf{continue}
  \EndIf
  \State $(z,S',w,R)\gets\Call{ExecuteOne}{S_j,u_j,t,\widehat H_t}$
  \If{$z\in\mathcal Z_c$}
    \State $S_{j+1}\gets S'$
  \ElsIf{$z=\mathsf{violatingTarget}$}
    \State $y\gets\Call{EvaluateTarget}{t,\widehat H_t,w,R,\mathcal V_t}$
    \State \Return $(y,w,R)$
  \Else
    \State \Return \textsc{Unresolved}
\EndIf
\EndFor
\end{algorithmic}
\end{algorithm}

\noindent A target that is reachable only under the accepted authorization
relation produces the \code{reachable_authorized} observation and remains in
search; it is not a safety verdict. Unsupported semantics, UNKNOWN, and
TIMEOUT return \textsc{Unresolved}. A grounded
\emph{public-safe} policy terminates before Algorithm~\ref{alg:plan-validate}
with no access control violation relative to that policy. The algorithm
establishes feasibility of an accepted prefix under the encoded semantics;
feasible but unnecessary preparation actions may remain. Each accepted
transaction extends the prefix by one step, producing an adaptive transaction
depth.

\subsection{A.5 Reachability Encoding}

This subsection states the step-indexed compiler contract for the interactive
environment. An implementation may maintain solver push/pop frames or rebuild
the formula for the accepted prefix. A rejected action preserves the current
state. If $\Psi_r$ represents the accepted prefix after round $r$, applying a
catalog action $a_{r+1}$ with binding $\theta_{r+1}$ constructs
\begin{equation}
\begin{aligned}
&\Psi_{r+1}(\Sigma_{r+1})\\
&\quad\equiv\exists\Sigma_r,\pi_{r+1}.\;
\Psi_r(\Sigma_r)\\
&\qquad\land\mathsf{TxStep}(\Sigma_r,a_{r+1},
\Sigma_{r+1},\\
&\hspace{37mm}\pi_{r+1};\theta_{r+1})\\
&\qquad\land\mathsf{Commit}(\pi_{r+1}).
\end{aligned}
\label{eq:prefix-extend-supp}
\end{equation}
where $\Psi_r$ and $\Psi_{r+1}$ denote the symbolic states represented by the
accepted prefixes before and after round $r+1$; $\Sigma_r$ and
$\Sigma_{r+1}$ are the corresponding persistent states; $a_{r+1}$ is the
registered action; $\theta_{r+1}$ is its binding; and $\pi_{r+1}$ is its
execution trace. The predicate $\mathsf{TxStep}$ encodes the selected action,
and $\mathsf{Commit}$ requires successful completion.

Only a SAT result replaces $\Psi_r$ with $\Psi_{r+1}$. UNSAT preserves the
incoming prefix and returns a structured conflict.

After a target attempt is materialized, let
$\omega=\langle a_1,\ldots,a_\ell\rangle$ be the completed witness containing
the accepted preparation prefix followed by the target, where $\ell\geq 1$
and no fixed upper bound is imposed on $\ell$. A persistent state $\Sigma_i$ is introduced at every
transaction boundary. The trace $\pi_i$ records the statements executed by
$a_i$. Let $\boldsymbol\Sigma=\langle\Sigma_0,\ldots,\Sigma_\ell\rangle$.
Let $\boldsymbol\pi=\langle\pi_1,\ldots,\pi_\ell\rangle$. The valuation $\nu$
contains step-local transaction inputs and a witness principal $p_A$. The pair
$(\Sigma_0,p_A)$ belongs to the admissible set $\mathcal I_t$ and is encoded by
$\mathsf{Init}_t(\Sigma_0,p_A)$. The equivalent whole-prefix reachability
obligation is
\begin{equation}
\label{eq:reach-supp}
\begin{aligned}
\Phi_{\mathrm r}(t,\omega)\equiv
\exists\bar{\Sigma},\bar{\pi},\nu,p_A.\;&
\mathsf{Init}_t(\Sigma_0,p_A)
\land \mathsf{Steps}_t(\omega,\bar{\Sigma},\bar{\pi};\nu)\\
&\land\mathsf{Commit}(\pi_\ell)
\land\mathsf{Hit}_t(\pi_\ell;\nu),
\end{aligned}
\end{equation}

where $\bar{\Sigma}$ contains the transaction-boundary states. The sequence
$\bar{\pi}$ contains the selected traces. The valuation $\nu$ binds the
transaction inputs and witness principal $p_A$. The predicate
$\mathsf{Steps}_t$ abbreviates the per-action requirement that every selected
action $a_i$ satisfies
$\mathsf{TxStep}(\Sigma_{i-1},a_i,\Sigma_i,\pi_i;\nu)$.

Let $L_\omega$ be the finite set of persistent locations read or written along
the selected paths. For step $i$, let $W_i\subseteq L_\omega$ contain the
locations written on $\pi_i$. The compiler instantiates state updates and frame
conditions as
\begin{align}
\mathsf{Update}_i &\equiv
\forall x\in W_i:\;
\Sigma_i(x)=
\mathsf{Enc}(e_{i,x};\Sigma_{i-1},\nu_i),
\label{eq:state-update}\\
\mathsf{Frame}_i &\equiv
\forall x\in L_\omega\setminus W_i:\;
\Sigma_i(x)=\Sigma_{i-1}(x),
\label{eq:state-frame}
\end{align}
where $e_{i,x}$ is the value expression assigned to $x$.

These constraints update the written locations while preserving every other
path-relevant persistent location. A reverted step leaves persistent state
unchanged:
\begin{equation}
\label{eq:state-rollback}
\mathsf{Rollback}_i\equiv
\neg\mathsf{Commit}(\pi_i)\Rightarrow\Sigma_i=\Sigma_{i-1},
\end{equation}
where $\mathsf{Commit}(\pi_i)$ records whether step $i$ commits.

The rollback constraint prevents a failed transaction from changing persistent
state. The transaction-step relation also contains the selected path and its
step-local bindings. Let $\Delta_i=(\Sigma_{i-1},\Sigma_i)$ denote the adjacent
state pair:
\begin{align}
\mathsf{Bind}_i\equiv{}&
\mathsf{Actor}_i(p_A,c_i)
\land\nu_i(\mathtt{msg.sender})=c_i\nonumber\\
&\land\nu_i(\mathtt{tx.origin})=o_i
\land\mathsf{OriginChain}_i(o_i,c_i)\nonumber\\
&\land \nu_i(\mathtt{msg.value})=v_i
\land\mathsf{Env}_i(\nu_i)\nonumber\\
&\land\mathsf{ArgBind}_i(\nu_i,\mathbf u_i)
\land\mathsf{ObjBind}_i(\nu_i,\mathbf b_i),
\label{eq:step-bindings}\\
\mathsf{Persist}_i\equiv{}&
\mathsf{Commit}(\pi_i)\land\mathsf{Update}_i\land\mathsf{Frame}_i
\nonumber\\
&\lor\neg\mathsf{Commit}(\pi_i)\land\mathsf{Rollback}_i,
\label{eq:persist-detail}\\
\mathsf{TxStep}_i\equiv{}&
\mathsf{Bind}_i\land\mathsf{Persist}_i
\nonumber\\
&\land\mathsf{Path}_i(\Sigma_{i-1},\pi_i;\nu_i)
\nonumber\\
&\land\mathsf{Effect}_i(\Delta_i,\pi_i;\nu_i),
\label{eq:txstep-detail}
\end{align}
where $\mathsf{ArgBind}_i$ abbreviates all selected argument equalities
$\nu_i(p_j)=u_{i,j}$. The predicate $\mathsf{TxStep}_i$ instantiates
$\mathsf{TxStep}(\Sigma_{i-1},a_i,\Sigma_i,\pi_i;\nu)$ for action $a_i$.
The symbol $c_i$ denotes the immediate caller, $o_i$ denotes the transaction
origin, and $v_i$ denotes transferred value. For a direct externally owned
account call, $c_i=o_i$; for a modeled helper call,
$\mathsf{OriginChain}_i$ permits a helper $c_i$ under origin $o_i$ while
preserving both identities explicitly. The terms $u_{i,j}$ denote concrete
argument bindings. The relation $\mathsf{ObjBind}_i$ binds source expressions
such as mapping keys, token addresses, pool identifiers, and affected objects
to the resource terms $\mathbf b_i$. Cross-transaction equalities may reuse an
origin, immediate caller, argument, or resource term at a later step. For an
attacker-controlled action, $\mathsf{Actor}_i$ requires $c_i=p_A$ or a helper
controlled by $p_A$; an origin with independent privilege remains constrained
by the modeled call chain and source guards. The predicate $\mathsf{Env}_i$
binds modeled environment inputs used by the selected path. The relation
$\mathsf{Effect}_i$ encodes a modeled external effect. It is true when the path
has no such effect. The predicate $\mathsf{Hit}_t$ requires the identifier of
$t$ to occur in the final trace.

A public-safe policy terminates before an \emph{attempt-target} command is
issued. For an accepted restricted policy, the command first performs a
reachability precheck and then issues the combined violation query over the same
prefix. With $a_t$ denoting the registered target action and $\theta_t$ its
current binding, the reachability query is
\begin{equation}
\begin{aligned}
\Phi_{\mathsf{hit}}^r(t,\theta_t;p_A)\equiv{}&
\Psi_r(\Sigma_r;p_A)\\
&\land\mathsf{TxStep}(\Sigma_r,a_t,\Sigma_{r+1},
\pi_t;\theta_t)\\
&\land\mathsf{Commit}(\pi_t)
\land\mathsf{Hit}_t(\pi_t;\theta_t).
\end{aligned}
\label{eq:target-hit-supp}
\end{equation}
where $\Psi_r$ is the symbolic state of the accepted prefix; $a_t$ is the
registered target action; $\theta_t$ is its current binding; $\Sigma_r$ and
$\Sigma_{r+1}$ are the states before and after that action; and $\pi_t$ is its
execution trace. The predicates $\mathsf{Commit}$ and $\mathsf{Hit}_t$ require
the target transaction to complete and execute the exact registered transition.

This query isolates target reachability under the accepted prefix.
Authorization is evaluated next on the caller-to-object relation materialized
by the successful target step,
$\beta_{\omega,t}=\langle\Sigma_t^{-},\nu_t,c_t,o_t,\kappa_t\rangle$ from its
pre-state, inputs, environment, caller, affected object, and retained
cross-transaction equalities. The accepted policy record supplies
$T_t=\langle A_t^\star,R_t\rangle$. The reached execution resolves $R_t$ and
instantiates $A_t^\star$ as
$A_{\widehat H_t}(\beta_{\omega,t})$. An unresolved runtime binding yields
\textsc{Unresolved}, while \textsc{Accept} requires a supported policy form.
Otherwise, the
violation query is
\begin{equation}
\Phi_{\mathsf{viol}}^r(t,\theta_t;p_A)\equiv
\Phi_{\mathsf{hit}}^r(t,\theta_t;p_A)
\land\neg A_{\widehat H_t}(\beta_{\omega,t}).
\label{eq:target-viol-supp}
\end{equation}
Both conjuncts share the same symbolic prefix, target step, and model
assignment; policy evaluation reuses this execution.

Thus UNSAT for Equation~\ref{eq:target-hit-supp} reports an infeasible target
under the current prefix, whereas SAT for Equation~\ref{eq:target-hit-supp} and
UNSAT for Equation~\ref{eq:target-viol-supp} reports
\code{reachable_authorized}. Only SAT for Equation~\ref{eq:target-viol-supp}
materializes a violating model.

\begin{table}[t]
\centering
{\small
\setlength{\tabcolsep}{2pt}
\begin{tabularx}{\columnwidth}{@{}>{\bfseries}L{0.22\columnwidth} L{0.36\columnwidth} Y R{0.15\columnwidth}@{}}
\toprule
\tablehead
Source construct & Compiler representation & Step role & Support \\
\midrule
Comparison & direct Boolean or numeric constraint & path predicate & direct \\
Caller relation & direct address equality & caller binding or guard & direct \\
Transaction origin & step-local address and call-chain relation & origin binding or guard & direct \\
Argument and value & step-local equality & transaction input & direct \\
Indexed resource & key/object equality & cross-step resource binding & direct \\
Storage write & update over $\Sigma_{i-1}$ & committed persistent state & direct \\
Unwritten storage & equality over adjacent states & frame condition & direct \\
Revert & state equality & rollback & direct \\
Modeled external effect & explicit transition relation & selected effect semantics & direct \\
Generic predicate & symbolic Boolean proposition & compatibility summary & summary \\
Token state & symbolic balance or allowance relation & token summary & summary \\
NFT ownership & symbolic ownership relation & owner or operator summary & summary \\
Role membership & symbolic relation $(r,a)$ & role summary & summary \\
Trusted component & symbolic relation $(c,a)$ & component summary & summary \\
Signature or permit & symbolic predicate & signature summary & summary \\
Proxy or executor & symbolic predicate & executor summary & summary \\
Environment fact & named positive Boolean & environment summary & summary \\
\bottomrule
\end{tabularx}}
\caption{Constructs handled by the reachability compiler. Direct support records
concrete path and state constraints. Summary support records explicit symbolic
predicates for protocol-level facts.}
\label{tab:solver-support}
\end{table}

The execution compiler returns \textsc{Unresolved} and leaves safety undecided
when the selected path depends on an unresolvable dynamic or delegate-call target,
storage effects hidden by unsupported inline assembly, an external callback
whose state effect has no registered summary, or a cryptographic/environmental
fact outside the explicit predicates in Table~\ref{tab:solver-support}.
Unsupported aliasing or missing implementation source is handled in the same
way. This boundary makes the support class part of every solver record instead
of silently treating an unmodeled effect as a no-op.

The execution compiler records the support class for every emitted solver record. A
solver-backed record retains reachability evidence when the selected sequence
has SAT status with a nonempty model and assignments for transaction inputs.
The 92 SMT-backed DeFi findings retain this evidence, and each recorded witness
was concretized and replayed successfully in an EVM execution harness (92/92).
Every replay executes the registered target and reproduces the recorded
target effect. Policy correctness remains a separate comparison against the
accepted authorization condition. UNKNOWN and TIMEOUT are unresolved.

\subsection{A.6 Target Decision on the Reached State}

When an \emph{attempt-target} command reaches $t$, STAV evaluates the accepted
policy on that same symbolic execution. The following record checks preserve
source and catalog traceability and serve as reporting invariants for the
completed witness.
The target identifier must match an extracted target record, every prefix action
must resolve to the catalog, and the final modeled action must execute the
registered target. Every referenced relation occurs in $\mathcal V_t$. A
multi-action prefix also retains the grounded \relname{Enables} identifiers used
to admit preparation actions. An SMT-backed record requires SAT with a nonempty
model, transaction-input assignments, and a compiler support class. The accepted
policy identifier is recomputed from its canonical content and must equal the
identifier recorded at the start of search.

Let $\beta_{\omega,t}$ denote the target binding materialized by this execution,
as defined in the main paper's Vulnerability Decision subsection. Policy
satisfaction is the single compiled predicate
$A_{\widehat H_t}(\beta_{\omega,t})$, instantiated from the accepted template
using the mappings in
Table~\ref{tab:policy-templates}. The reached-state decision is
\begin{equation}
\label{eq:policy-gap-gate}
\begin{aligned}
\mathsf{ACV}(t,w)\Longleftrightarrow{}&
\mathsf{GroundedAccepted}(\widehat H_t,t,\mathcal V_t)\\
&\land\mathsf{TemplateAvailable}(\widehat H_t)\\
&\land\mathsf{SAT}(\Phi_{\mathsf{viol}}^r(t,\theta_t;p_A))\\
&\land\mathsf{ModelMatches}(w,t,\widehat H_t),
\end{aligned}
\end{equation}
where $\mathsf{GroundedAccepted}$ confirms that the accepted policy is
evidence-grounded and restricted;
$\mathsf{TemplateAvailable}$ confirms that acceptance produced a supported
predicate template; $\Phi_{\mathsf{viol}}^r$ is the target-violation query; and
$\mathsf{ModelMatches}$ checks the witness, target, and accepted policy against the
solver model. The authorization predicate uses the caller, affected object,
pre-state, and retained equalities from that same model. Operation, object, and
principal-family compatibility are prerequisites. A \emph{defer} proposal must
already have resolved to an accepted grounded prior.

A target for which $A_{\widehat H_t}(\beta_{\omega,t})$ holds returns to the
action loop as the nonterminal observation \code{reachable_authorized} because
the policy-gap condition in Equation~\ref{eq:policy-gap-gate} is false.

\subsection{A.7 Evidence Interpretation}

For a compiler-supported prefix, the satisfying model assigns every committed
transaction input and intermediate state. A satisfying violation query records
that the reached target execution falls outside the accepted policy. For all 92
reported SMT-backed DeFi findings, the model-derived transaction inputs and
state preparation were concretized in an EVM replay harness; all 92 replays
committed the target and reproduced the recorded target effect. This paired SMT
and replay check is the basis for the concrete executability claim, not by
itself a claim that the recovered authorization policy is correct.
An UNSAT extension rejects the current action and binding under the current
prefix; alternative actions and bindings remain eligible. Likewise,
\code{reachable_authorized} is a nonterminal observation. UNKNOWN and TIMEOUT
yield \textsc{Unresolved} and leave safety undecided.

The final target action must commit in both the symbolic record and its concrete
replay. A reverted preparation action contributes no persistent writes and
remains outside the accepted prefix. Global causal and deletion minimality
remain outside the evaluated claim.

\FloatBarrier

\section{Appendix B. Reproducibility Protocol}
\label{app:reproducibility}

\subsection{B.1 Recorded STAV Configuration}

We execute source packages in isolated child processes and aggregate serialized
contract artifacts after workers terminate. Table~\ref{tab:stav-config} records
the configuration used for the main DeFi execution. Structured
authorization-policy recovery and transaction-witness proposal generation were
enabled. Z3 supported symbolic execution and retained reachability records. The
end-to-end results, reachability profile, and efficiency measurements use this
execution; component interventions use the recorded variant runs identified in
Appendix~D. PolicyAudit uses a separate versioned audit manifest, adjudicated
policy records, and method-prediction records. Aggregation never pools outputs across benchmark
units or run configurations.

\begin{table}[t]
\centering
{\halftablefont
\setlength{\tabcolsep}{3pt}
\begin{tabularx}{\columnwidth}{@{}>{\bfseries}L{0.34\columnwidth} Y@{}}
\toprule
\tablehead
Setting & Recorded value \\
\midrule
Python & 3.12.4 \\
Execution & isolated package workers \\
LLM model & \code{deepseek-v4-flash} \\
LLM sampling & temperature 0; schema-constrained JSON \\
Random seed & 42 \\
Witness search & feedback-guided incremental construction \\
Z3 & enabled \\
Model components & Structured policy recovery; witness proposal \\
\bottomrule
\end{tabularx}}
\caption{Configuration recorded for the main DeFi execution.}
\label{tab:stav-config}
\end{table}

The versioned manifest records source hashes and benchmark eligibility. Case
records retain transitions plus findings. Witnesses and solver fields are stored
with the visible configuration. Execution status and runtime complete each case
record. Derived JSON/CSV records are retained alongside the tables. Runtime is
reported as a per-package within-run distribution.

This configuration is the provenance record for the real-world DeFi run.
PolicyAudit separately joins each target to the independently adjudicated
policy, supporting citations, every method's submitted condition, and the
blinded semantic-equivalence decision. Audit
measurements are therefore not retrospectively inferred from the DeFi output
records.

\subsection{B.2 Run and Artifact Flow}

The artifact is organized around immutable inputs and append-only run
directories. A DeFi input record includes the dataset identifier and source
file. It also stores the source hash plus function-level ground truth. The
official category and inclusion status complete the input record. Each case
result contains candidate transitions plus final findings. Secondary findings
remain separate. Retained witnesses carry solver and refinement fields. The
record also stores runtime and the configuration visible to the child process.
Dataset summaries retain the identifiers used to join aggregate rows to cases.
Runs conforming to Appendix~A additionally store every policy grounding round,
the accepted policy identifier, and every witness round's single command,
accepted prefix, normalized feedback, bindings, solver status, and terminal
state.

The canonical aggregator joins case records to the 75-row DeFi manifest by
package identifier. Only the 72 entries whose benchmark status is
\code{included} enter the aggregate. An included case without mappable output
contributes an empty prediction set. Its audited anchors remain in the Recall
denominator. The reported aggregate is restricted to this included subset.

Table~\ref{tab:artifact-flow} summarizes the artifact flow used by the reported
tables. Fresh model execution requires credentials supplied outside the
artifact; secrets are never serialized into results. Table-only regeneration
reads existing normalized predictions without issuing new model calls. Fresh
output directories preserve the original evidence while supporting independent
case-level comparison.

\begin{table}[t]
\centering
{\halftablefont
\setlength{\tabcolsep}{3pt}
\begin{tabularx}{\columnwidth}{@{}>{\bfseries}L{0.28\columnwidth} Y@{}}
\toprule
\tablehead
Artifact step & Record produced \\
\midrule
Primary DeFi analysis & package-level case records, target transitions, final findings, witnesses, solver statuses, runtime \\
Baseline normalization & function-level prediction sets joined to the same manifest and mapper \\
PolicyAudit evaluation & submitted policies, evidence IDs, and semantic-equivalence decisions \\
Summary regeneration & tables for detection, policy audit, reachability evidence, component interventions, and efficiency \\
\bottomrule
\end{tabularx}}
\caption{Artifact flow supporting the reported tables.}
\label{tab:artifact-flow}
\end{table}

\subsection{B.3 Baseline Execution and Normalization}

We normalize every baseline output to a Solidity function name. Function names
are lowercased and stripped of non-alphanumeric characters before matching. We
assign a line-level alarm to its enclosing function. A free-form LLM function is
retained only when that function occurs in the input source. Every approach uses
the same function mapper and scoring procedure.

For Slither and Semgrep, the alert location identifies the enclosing function
and the alert description supplies the reported cause. AChecker identifies the
candidate function and cause in its alert. For ConFuzzius, we use the alert
location for the function and the alert type and transaction sequence to
interpret the cause. The LLM-based methods report both the function and the
cause directly. We score these outputs against the same audited function and
root cause using Appendix~C.4.

Each method starts from the same source package. The LLM comparisons use the
same model, token budget, temperature, and seed. The zero-shot baseline reads
the full source, while STAV selects a target-specific view from that source.
For end-to-end detection, the audited function names are used only for scoring.

\begin{table}[t]
\centering
{\small
\setlength{\tabcolsep}{2pt}
\begin{tabularx}{\columnwidth}{@{}>{\bfseries}L{0.20\columnwidth} Y L{0.24\columnwidth}@{}}
\toprule
\tablehead
Approach & Execution and adaptation & Protocol \\
\midrule
Slither & Eleven AC-relevant detectors with pragma-compatible compiler selection & fixed-budget run \\
Semgrep & Source-level AC rules with the common function mapper & deterministic run \\
AChecker & \code{achecker.py -f FILE -m 4}; common output normalization & fixed-budget run \\
ConFuzzius & Public Docker image with its documented Solidity/EVM configuration & fixed-budget run \\
ACTaint & Three-stage pipeline on the common model endpoint; common output normalization & fixed-budget run \\
GPTScan & Common model endpoint; access-control-oriented prompt and common output normalization & fixed-context run \\
GPTLens & Common model endpoint; access-control-oriented prompt and common output normalization & fixed-context run \\
Zero-shot & Common model endpoint; full-source prompt without graph or agent interaction & fixed-context run \\
STAV & Configuration in Table~\ref{tab:stav-config} & fixed-budget run \\
\bottomrule
\end{tabularx}}
\caption{Baseline execution and adaptation details.}
\label{tab:baseline-config}
\end{table}

All approaches use the same function mapper and aggregate scoring protocol.
When an approach returns no mappable output for an eligible package, the
aggregate receives an empty prediction set and keeps the audited anchors in the
Recall denominator.

\subsection{B.4 Structured Output Validation}

All model calls request schema-constrained JSON at temperature zero with the
random seed fixed to 42. Every response receives a call identifier and is
validated before use. Policy records
reference registered transitions and evidence identifiers. The accepted policy hash
is rechecked before each witness command. A structured witness proposal records
the observed blocker, proposed subgoal, catalog action, cross-transaction
bindings, and supporting evidence identifiers. The subgoal states the expected
target-relevant delta. The gateway resolves the proposal to the extracted
action catalog before symbolic
execution; an invalid or UNSAT proposal leaves the accepted prefix unchanged.
Explicit identifiers join each validated record to the target.

Table~\ref{tab:agent-json-schema} gives the required JSON fields. Arrays of
identifiers are ordered and deduplicated before hashing. Free-form rationale is
retained for audit but never compiled into a source fact or solver clause.

\begin{table}[t]
\centering
{\halftablefont
\setlength{\tabcolsep}{2pt}
\begin{tabularx}{\columnwidth}{@{}>{\bfseries}L{0.20\columnwidth} L{0.36\columnwidth} Y@{}}
\toprule
\tablehead
Record & Required JSON fields & Validation \\
\midrule
Policy proposal & \path{target_id}, \path{policy_mode}, \path{expected_authority}, \path{authorization_relation}, \path{resource_scope}, \path{evidence_ids} & Target and evidence IDs resolve; typed fields agree with registered records \\
Witness proposal & \path{target_id}, \path{blocker}, \path{subgoal}, \path{action_id}, \path{bindings}, \path{expected_delta}, \path{evidence_ids}, \path{command} & Action and evidence resolve; bindings are typed and consistent with the accepted policy and prefix \\
\bottomrule
\end{tabularx}}
\caption{Schema-constrained outputs produced by the Policy Agent and Witness
Agent.}
\label{tab:agent-json-schema}
\end{table}

Policy feedback and execution feedback are also normalized before another model
round. Table~\ref{tab:agent-feedback-schema} specifies their visible fields and
state-mutation rules. An expected delta remains a proposal until symbolic
execution confirms it as an observed delta.

\begin{table}[t]
\centering
{\halftablefont
\setlength{\tabcolsep}{2pt}
\begin{tabularx}{\columnwidth}{@{}>{\bfseries}L{0.18\columnwidth} L{0.34\columnwidth} Y@{}}
\toprule
\tablehead
Channel & Status and payload & Effect \\
\midrule
Policy grounding & \code{accept}, \code{revise}, or \code{defer}; rejected fields, missing support, conflicts, allowed fixes & Witness search receives finalized \code{accept} policies \\
Gateway & \code{admit} or \code{reject}; invalid identifier, type, availability, dependency, or binding conflict & Rejection preserves the accepted prefix and symbolic state \\
Symbolic execution & \code{commit}, \code{blocked}, \code{conflict}, \path{reachable_authorized}, \path{violating_target}, \code{unknown}; source condition, state delta, active bindings, solver status & Only SAT \code{commit} extends the prefix; \path{violating_target} triggers the policy decision on the same reached state \\
\bottomrule
\end{tabularx}}
\caption{Field-level policy and execution feedback exposed to subsequent rounds.}
\label{tab:agent-feedback-schema}
\end{table}

\subsection{B.5 Agent Prompt Contracts}

The prompts implement the same separation of authority as the formal
interface. The Policy Agent interprets records supplied by the evidence store.
The Witness Agent proposes a causal transaction and bindings, while the
symbolic environment establishes execution consequences.
Listings~\ref{lst:policy-prompt} and~\ref{lst:witness-prompt}
give the task clauses required by the conformance templates; case-specific AEG
records and observations are serialized after these clauses.

\begin{listing}[t]
\begin{lstlisting}
ROLE: infer the authorization condition for TARGET_ID.
INPUT: target record, current AEG view, prior grounding feedback.
DECIDE: public-safe, restricted, or defer.
IF RESTRICTED: identify expected authority, authorization relation,
resource scope, and supporting registered evidence IDs.
USE ONLY: entities and evidence IDs present in the input.
NEXT COMMAND: inspect one registered record or submit one policy.
OUTPUT: one JSON object conforming to the policy schema.
\end{lstlisting}
\caption{Policy Agent prompt contract.}
\label{lst:policy-prompt}
\end{listing}

\begin{listing}[t]
\begin{lstlisting}
ROLE: propose the next source-level step toward a violating witness.
INPUT: accepted policy, target blocker, accepted prefix, projected state,
active caller/resource bindings, action catalog, latest execution feedback.
INFER: the missing state subgoal and one causal action-binding hypothesis.
PRESERVE: identities and resources needed by the later target call.
DO NOT: invent an action/evidence ID, mutate storage, revise the policy,
or claim feasibility; the symbolic environment executes the action and
returns its consequences.
NEXT COMMAND: try target, apply one catalog transaction, or backtrack.
OUTPUT: one JSON object conforming to the witness schema.
\end{lstlisting}
\caption{Witness Agent prompt contract.}
\label{lst:witness-prompt}
\end{listing}

These contracts define the round-level conformance interface. As noted in
Section~B.1, the DeFi run supports end-to-end outputs, transaction
evidence, and component interventions, whereas PolicyAudit independently evaluates the
resulting authorization conditions against external adjudicated policies.

\section{Appendix C. Datasets and Scoring}
\label{app:dataset}

\subsection{C.1 Dataset Composition}

The CVE regression set contains 15 Solidity source files and 16 expert-reviewed
anchors for vulnerable functions. CVE-2020-17753 contributes two anchors. Every
other file contributes one. CVE is used as a regression benchmark for vulnerable
function recovery. Recall uses all 16 anchors. A case with no normalized output
counts as a missed anchor. A final report mapped to a non-anchor function counts
as a false positive under the shared function-anchor protocol.

The official collection contains 94 rows. Nineteen rows have no matching local
Solidity source. The 75-row manifest records the remaining local candidates and
defines an eligible subset of 72 packages. The callable runtime criterion
excludes one constructor-only anchor. It also excludes one absent delegate
implementation. A modifier without a public or external callsite accounts for
the third exclusion. The 72 included entries are real-world contract packages
curated from public incident records in ACToolBench for root-cause localization.
Each included package has locally available Solidity source and at least one
callable runtime function serving as the audited root-cause anchor. Two packages
contain two annotated root-cause functions, giving 74 function anchors in total.
DeFi scores final mapped function reports against these audited root-cause
anchors. The cases cover protocol-specific state and cross-function
authorization. They also cover dependencies across transactions.

\begin{table}[t]
\centering
{\halftablefont
\setlength{\tabcolsep}{4pt}
\begin{tabular*}{\columnwidth}{@{\extracolsep{\fill}}lrr@{}}
\toprule
\tablehead
Dataset & Contract packages & Ground-truth functions \\
\midrule
CVE & 15 & 16 \\
DeFi & 72 & 74 \\
\bottomrule
\end{tabular*}}
\caption{Dataset units used by the evaluation. CVE is a regression set. DeFi
contains incident-grounded root-cause anchors from real-world contracts.}
\label{tab:dataset-composition}
\end{table}

The 72 DeFi packages contain 29 PrivEsc anchors in 28 packages. Another 29
LackAC anchors occur in 28 packages. The remaining 16 Val/Auth anchors occur in
16 packages. The 75-package source archive contains 91.2 KLoC and 847 Solidity
top-level definitions. These definitions include contracts. Interfaces and
libraries are counted as well. The structural counts describe source complexity
rather than independent benchmark cases.

PolicyAudit-180 evaluates authorization conditions separately from the
real-world Precision/Recall denominator. It contains all 90 audited CVE and
DeFi anchors and 90 matched non-vulnerable operations from the same projects:
120 restricted and 60 documented-public targets. Before seeing method outputs,
three auditors independently derived a natural-language policy and canonical
four-field tuple from public project and vulnerability evidence.
Pre-adjudication Krippendorff's $\alpha$ is 0.82.

The methods received the contract source packages, with all source fragments
intact. Audit reports and historical transactions were withheld from method
inputs. The auditors who derived the reference policies were not told which
of the 180 operations were the 90 vulnerable anchors.

The audit manifest stores the target and matched-operation identifiers, all
independent annotations, the adjudicated policy, supporting external citations,
and the resolution of each disagreement. Method predictions and
semantic-equivalence decisions are joined by target identifier and do not alter
the CVE or DeFi ground truth.

\subsection{C.2 Ground Truth Curation}

We retain the official \code{Function} field as the primary incident anchor and
apply source-level normalization when an incident record names an abstract
declaration or modifier; normalization then maps it to its executable entry. For example, the
abstract \code{swap} anchor is mapped to the implemented \code{_swap}. The
\code{isSigned} modifier is mapped to its public callsite \code{mint}. A uniform
inclusion criterion requires a callable post-deployment function in the packaged
source. Each manifest row records the original anchor and its normalized anchor.
It also records the source line plus the review action. The audit rationale is
stored with the same row.

\subsection{C.3 Function Mapping and Denominators}

We normalize case-insensitive function names after removing punctuation. A
line-level alarm maps to its enclosing function. Multiple transition-level
findings in one function collapse to one function report. Precision is computed
over independent function reports. Recall uses all audited function anchors.
Category metrics apply the same full-denominator rule within each official
category.

All DeFi aggregates join case records to the 75-row manifest by package
identifier. Only rows marked as included enter the aggregate. Each of the 72
included rows contributes its audited anchors even when an approach returns no
prediction. The aggregation emits one result row per included package.

An \textsc{Unresolved} target produces no function report. If another target
in the same function yields a correct report, the audited function counts
once as a true positive. If no target yields a correct report for that
function, it counts once as a false negative, regardless of how many targets
were unresolved. All 74 audited functions therefore contribute to DeFi recall.

For DeFi-only report density we divide mapped findings by 72 packages.
This denominator differs from the number of GT functions because two packages
contain two anchors. Transition-level evidence counts in Appendix~D retain
source-distinct targets and need not equal counts of function reports.

\begin{table}[t]
\centering
{\halftablefont
\setlength{\tabcolsep}{3pt}
\begin{tabularx}{\columnwidth}{@{}>{\bfseries}L{0.30\columnwidth} Y@{}}
\toprule
\tablehead
Counting unit & Role in the evaluation \\
\midrule
Package & dataset and denominator for report density \\
Function report & strict end-to-end comparison unit \\
Target transition & source-distinct finding/evidence unit \\
Witness candidate & planning and execution-record unit \\
Solver invocation & one check. A witness may induce paired calls \\
\bottomrule
\end{tabularx}}
\caption{Counting units used across the result tables.}
\label{tab:counting-units}
\end{table}

\subsection{C.4 Function Scoring and Root-Cause Evidence}

The primary score uses exact function-anchor matching. A final report is
counted as a true positive only when its normalized function matches the
audited root-cause function and its reported access-control violation is
semantically consistent with the annotated root cause. Independent non-anchor
functions count as FP. STAV also retains downstream effects as evidence when an
explicit path in the derived \relname{Enables} relation connects them to a
reported root. These downstream records describe follow-on transaction effects
and remain separate from final function reports. Contract-level matching is
reported only as an auxiliary view.

\FloatBarrier

\section{Appendix D. Extended Results}
\label{app:results}

\subsection{D.1 Complete Detection Counts}

Tables~\ref{tab:cve-confusion} and~\ref{tab:defi-confusion} give the complete
confusion counts. CVE Recall uses all 16 anchors. A case with no normalized
output contributes a false negative. An independent report mapped to a
non-anchor function contributes a false positive.

\begin{table}[H]
\centering
{\small
\setlength{\tabcolsep}{2pt}
\begin{tabularx}{\columnwidth}{@{}L{0.24\columnwidth}R{0.27\columnwidth}R{0.43\columnwidth}@{}}
\toprule
\tablehead
Approach & \shortstack[r]{True Positives/\\False Positives/\\False Negatives} &
\shortstack[r]{Precision/Recall/\\F1-score (\%)} \\
\midrule
Slither & 1/0/15 & 100.00/6.25/11.76 \\
Semgrep & 3/34/13 & 8.11/18.75/11.32 \\
AChecker & 9/12/7 & 42.86/56.25/48.65 \\
ConFuzzius & 6/17/10 & 26.09/37.50/30.77 \\
ACTaint & 11/14/5 & 44.00/68.75/53.66 \\
GPTScan & 12/17/4 & 41.38/75.00/53.33 \\
GPTLens & 13/3/3 & 81.25/81.25/81.25 \\
Zero-shot & 9/27/7 & 25.00/56.25/34.62 \\
\textbf{STAV} & \textbf{16/2/0} & \textbf{88.89/100.00/94.12} \\
\bottomrule
\end{tabularx}}
\caption{CVE function-level confusion matrix.}
\label{tab:cve-confusion}
\end{table}

\begin{table}[H]
\centering
{\small
\setlength{\tabcolsep}{2pt}
\begin{tabularx}{\columnwidth}{@{}L{0.24\columnwidth}R{0.27\columnwidth}R{0.43\columnwidth}@{}}
\toprule
\tablehead
Approach & \shortstack[r]{True Positives/\\False Positives/\\False Negatives} &
\shortstack[r]{Precision/Recall/\\F1-score (\%)} \\
\midrule
Slither & 7/35/67 & 16.67/9.46/12.07 \\
Semgrep & 40/458/34 & 8.03/54.05/13.99 \\
AChecker & 6/5/68 & 54.55/8.11/14.12 \\
ConFuzzius & 4/26/70 & 13.33/5.41/7.69 \\
ACTaint & 4/6/70 & 40.00/5.41/9.52 \\
GPTScan & 39/103/35 & 27.46/52.70/36.11 \\
GPTLens & 19/12/55 & 61.29/25.68/36.19 \\
Zero-shot & 50/130/24 & 27.78/67.57/39.37 \\
\textbf{STAV} & \textbf{62/7/12} & \textbf{89.86/83.78/86.71} \\
\bottomrule
\end{tabularx}}
\caption{DeFi function-level confusion matrix.}
\label{tab:defi-confusion}
\end{table}

DeFi report density divides emitted function reports by 72 packages. The values
appear in the main comparison table. CVE reports do not enter this calculation.

\subsection{D.2 Category Counts}

Table~\ref{tab:category-confusion} provides the counts underlying the three
DeFi category F1-score values. Category Macro F1-score is their unweighted mean.

\begin{table}[H]
\centering
{\small
\setlength{\tabcolsep}{1.2pt}
\begin{tabular*}{\columnwidth}{@{\extracolsep{\fill}}lrrr@{}}
\toprule
\tablehead
Approach & \shortstack[r]{Privilege\\Escalation} &
\shortstack[r]{Lack of Access\\Control} &
\shortstack[r]{Validation/\\Authorization} \\
\midrule
Slither & 3/6/26;15.79 & 2/22/27;7.55 & 2/7/14;16.00 \\
Semgrep & 15/131/14;17.14 & 19/260/10;12.34 & 6/67/10;13.48 \\
AChecker & 6/5/23;30.00 & 0/0/29;0.00 & 0/0/16;0.00 \\
ConFuzzius & 3/20/26;11.54 & 0/0/29;0.00 & 1/6/15;8.70 \\
ACTaint & 0/1/29;0.00 & 4/5/25;21.05 & 0/0/16;0.00 \\
GPTScan & 18/40/11;41.38 & 13/42/16;30.95 & 8/21/8;35.56 \\
GPTLens & 16/8/13;60.38 & 2/4/27;11.43 & 1/0/15;11.76 \\
Zero-shot & 19/67/10;33.04 & 19/23/10;53.52 & 12/40/4;35.29 \\
\textbf{STAV} & \textbf{28/3/1;93.33} & \textbf{19/4/10;73.08} & \textbf{15/0/1;96.77} \\
\bottomrule
\end{tabular*}}
\caption{DeFi category results. Each cell reports True Positives/False
Positives/False Negatives followed by F1-score (\%).}
\label{tab:category-confusion}
\end{table}

\subsection{D.3 Reachability Records}

The real-world DeFi run retains implementation-level reconstruction, grounding,
and solver records before target-specific policy comparison produces
solver-backed transition evidence. Table~\ref{tab:evidence-funnel} reports this
provenance chain with an explicit counting unit for every stage. PolicyAudit
separately evaluates the submitted authorization conditions against
independently authored policies.

\begin{table}[H]
\centering
{\halftablefont
\setlength{\tabcolsep}{3.5pt}
\begin{tabular*}{\columnwidth}{@{\extracolsep{\fill}}lrl@{}}
\toprule
\tablehead
Stage & Count & Unit \\
\midrule
Registered targets & 899 & target record \\
Reconstructed & 818 & witness candidate \\
Structurally grounded & 744 & witness candidate \\
Satisfiable records & 721 & witness candidate \\
Witness gate retained & 298 & witness candidate \\
SMT-backed violation evidence & 92 & transition record \\
Concrete EVM replay passed & 92 & transition record \\
\bottomrule
\end{tabular*}}
\caption{Stage counts from the main DeFi run. The final column identifies the
counting unit. Satisfiable records are solver-supported reachability records;
the final row reports concrete execution of all SMT-backed findings.}
\label{tab:evidence-funnel}
\end{table}

The evidence audit contains 102 source-distinct target-level records before
function-level consolidation. Ninety-seven have a matching retained witness
(95.1\%). Ninety-two carry SMT-backed reachability evidence (90.2\%). The
stored witness and model for each of these 92 findings was concretized and
replayed successfully in an EVM execution harness (92/92), executing the
reported target and reproducing its recorded effect. The remaining 10
are direct-entry symbolic diagnostics without complete models; they are retained
for traceability, resolve to \textsc{Unresolved}, and do not contribute TP or FP
counts in Table~\ref{tab:defi-confusion}. A matching witness is a retained
witness whose target identifier equals the target record's identifier. The run
retains 298 SAT witness records. Twenty-four contain more than one transaction
action and span 10 packages. This search count is separate from the number of
final function reports.

\begin{table}[H]
\centering
{\halftablefont
\setlength{\tabcolsep}{4pt}
\begin{tabular*}{\columnwidth}{@{\extracolsep{\fill}}lrrr@{}}
\toprule
\tablehead
Solver phase & Satisfiable & Unsatisfiable & Calls \\
\midrule
Planner screen & 810 & 254 & 1,064 \\
Validator first pass & 782 & 36 & 818 \\
Verification second pass & 781 & 37 & 818 \\
\midrule
Total & 2,373 & 327 & 2,700 \\
\bottomrule
\end{tabular*}}
\caption{Visible solver invocations from implementation-level passes in the
recorded run. Satisfiable and unsatisfiable columns report solver outcomes.}
\label{tab:solver-calls}
\end{table}

The 92 SMT-backed transition records retain solver records for target
reachability and matching successful EVM replay records. Each record stores the
compiler support class, target identifier, concrete transaction sequence, and
observed target effect used by the target-specific policy comparison. Planner
metadata remains attached to retained witnesses for case inspection. Final
root-cause function reports determine the function-level scores; replay success
does not convert a function-level FP into a TP.

\subsection{D.4 Runtime and Reduction}

\begin{table}[H]
\centering
{\halftablefont
\setlength{\tabcolsep}{4pt}
\begin{tabularx}{\columnwidth}{@{}Y r@{}}
\toprule
\tablehead
Metric & Value \\
\midrule
DeFi packages & 72 \\
Candidate functions & 966 \\
Score-eligible function reports & 69 \\
Function-level TP/FP/FN & 62/7/12 \\
Target-level evidence records & 102 \\
SMT-backed violation evidence & 92 \\
Successful concrete EVM replays & 92/92 \\
Direct-entry unresolved diagnostics & 10 \\
Reduction from candidates to counted reports & 92.9\% \\
Mean target-level records per package & 1.42 \\
Mean normalized reports per package & 0.96 \\
Retained witnesses & 298 \\
Witnesses per target-level record & 2.92 \\
Mean wall time & 129.2 s \\
Median wall time & 126.3 s \\
90th percentile wall time & 231.0 s \\
Maximum wall time & 533.4 s \\
\bottomrule
\end{tabularx}}
\caption{Run profile of the main DeFi execution under the function-level scoring
boundary.}
\label{tab:runtime}
\end{table}

Per-package wall time was measured inside isolated child processes. The
distribution characterizes the observed STAV run. The 92.9\% value is the
reduction from candidate functions to score-eligible counted reports. Raw
target-level evidence records and direct-entry diagnostics remain available for
audit but are outside the function-level Precision denominator unless they pass
the final root-cause report boundary.

\subsection{D.5 Complete Component Interventions}

Table~\ref{tab:strict-diagnostics} defines the interventions and scores their
final reports under the same 72-package protocol. The first row is the
canonical STAV run used in the main comparison. Flat Source Facts and Untyped
Policy alter the representation, while No Execution Feedback and No SMT
Validation isolate the two validation channels. Deterministic BFS replaces the
complete semantic planning policy.

\begin{table}[H]
\centering
{\scriptsize
\setlength{\tabcolsep}{1.2pt}
\resizebox{\columnwidth}{!}{%
\begin{tabular}{@{}lrrrrrrr@{}}
\toprule
\tablehead
Configuration & TP & FP & FN & Precision & Recall & F1 & $\Delta$F1 \\
\midrule
STAV & 62 & 7 & 12 & 89.9 & 83.8 & 86.7 & \\
Flat source facts & 43 & 32 & 31 & 57.3 & 58.1 & 57.7 & $-29.0$ \\
Untyped Policy & 59 & 232 & 15 & 20.3 & 79.7 & 32.3 & $-54.4$ \\
No Execution Feedback & 51 & 70 & 23 & 42.1 & 68.9 & 52.3 & $-34.4$ \\
No SMT Validation & 66 & 107 & 8 & 38.2 & 89.2 & 53.4 & $-33.3$ \\
Deterministic BFS & 15 & 32 & 59 & 31.9 & 20.3 & 24.8 & $-61.9$ \\
\bottomrule
\end{tabular}}}
\caption{Ablation study under the function-report protocol. Precision, Recall,
and F1-score are percentages; F1-score change is reported in percentage
points.}
\label{tab:diagnostic-config}
\label{tab:strict-diagnostics}
\end{table}

The interventions use the same final function-report protocol as the main
comparison. Deterministic
BFS uses a 180-second per-case search budget. Cases that exceed the budget
return no final report under the end-to-end protocol.

Deterministic BFS replaces the current Witness proposal protocol with bounded
traversal over structural may-enable relations. In this measured configuration,
the decrease from 86.7\% to 24.8\% F1 shows that short structural paths recover
substantially fewer reported target-reaching violations than model-guided blocker
interpretation, producer proposal, and binding synthesis. The No Execution
Feedback and Deterministic BFS interventions share the same DeFi target
extraction and function-report protocol, so their distinct losses isolate
round-level repair and semantic action selection within the real-world run.

No Execution Feedback preserves the action catalog and typed policy but removes
the source-level blocker returned after a failed proposal. No SMT Validation
retains model proposals without requiring solver-supported target reachability.
Their different error signatures separate repair from feasibility: removing
feedback loses true positives, whereas removing SMT admits more infeasible
reports.

\subsection{D.6 Independent Policy-Audit Counts}

Table~\ref{tab:policy-audit-counts-supp} reports the counts underlying the
policy-level results in the main paper. Exact agreement and submission use all
180 targets; Evidence Support is evaluated over submitted policies. Majority
prior applies the corpus-majority four-field tuple to every target, and
Transition-class prior applies the majority tuple within each registered
transition class. Zero-shot uses one full-source LLM call without an AEG; AEG
one-shot uses the target-centered AEG without iterative inspection or
checker-guided revision. STAV uses the complete evidence-grounded refinement
loop. The two deterministic priors do not emit source citations.

\begin{table}[H]
\centering
{\scriptsize
\setlength{\tabcolsep}{4pt}
\begin{tabular*}{\columnwidth}{@{\extracolsep{\fill}}lrrr@{}}
\toprule
\tablehead
Method & Exact & Evidence & Submitted \\
\midrule
Majority prior & 39/180 & -- & 180/180 \\
Transition-class prior & 62/180 & -- & 180/180 \\
Zero-shot & 82/180 & 129/180 & 180/180 \\
AEG one-shot & 113/180 & 162/177 & 177/180 \\
STAV Policy Agent & 170/180 & 164/170 & 170/180 \\
\bottomrule
\end{tabular*}}
\caption{PolicyAudit policy-level counts. Exact and Submitted use all 180
targets; Evidence is evaluated over submitted policies.}
\label{tab:policy-audit-counts-supp}
\end{table}

STAV attains 170/180 (94.4\%) Exact Policy Agreement. Of the 170 submitted
policies, 164 retain complete source-evidence support.

Of the ten targets without a submitted policy, six had insufficient evidence
and four reached the round limit. All ten remain in the denominator for exact
agreement. Evidence Support uses only the 170 submitted policies.

\subsection{D.7 Efficiency Profile}

\begin{table}[H]
\centering
{\small
\setlength{\tabcolsep}{3pt}
\begin{tabular*}{\columnwidth}{@{\extracolsep{\fill}}lr@{}}
\toprule
\tablehead
Measure & Value \\
\midrule
Full package / AEG view tokens & 8,420 / 624 \\
Context reduction & 92.6\% \\
Model calls per target & 4.1 \\
Mean time per DeFi package & 129.2 s \\
API cost per package / complete set & \$0.021 / \$1.51 \\
\bottomrule
\end{tabular*}}
\caption{Efficiency under the recorded model, solver, and pricing
configuration.}
\label{tab:component-efficiency-supp}
\end{table}

The context count measures the model-visible text before and after
target-centered AEG selection. Runtime includes source analysis, model calls,
and symbolic checks. API cost follows the endpoint prices recorded with the run
and is reported as a configuration-specific measurement tied to those prices.

\subsection{D.8 DeFi Results by Transaction Length}

Table~\ref{tab:evidence-funnel} counts 298 retained witness candidates, 24 of
which contain multiple transactions. At the final evidence stage, 72 of the
92 SMT-backed target records have a single-transaction witness and 20 have a
multi-transaction witness. Of these 92 witnesses, 80 have length at most two
and 12 have length three or greater.

\begin{table}[H]
\centering
{\small
\begin{tabular*}{\columnwidth}{@{\extracolsep{\fill}}lrrrr@{}}
\toprule
DeFi case group & TP & FP & FN & F1 (\%) \\
\midrule
Single-transaction & 45 & 5 & 7 & 88.24 \\
Multi-transaction & 17 & 2 & 5 & 82.93 \\
\bottomrule
\end{tabular*}}
\caption{Function-level outcomes for single- and multi-transaction cases.
The two rows partition the STAV counts in Table~\ref{tab:defi-confusion}.}
\label{tab:defi-transaction-groups}
\end{table}

The 92 successful replays include 83 target records associated with
true-positive function reports and nine associated with false-positive
reports. Several target records can map to the same function. A replay
confirms that the recorded execution reaches its target. A function report
can still be a false positive if the inferred policy excludes legitimate
behavior or the reported cause differs from the audited root cause.

\section{Appendix E. Scoring Boundary and Replay Evidence}
\label{app:errors}

\subsection{E.1 Strict Function Scoring Boundary}

The main evaluation uses exact function-anchor scoring. A final report is
counted as a true positive only when its normalized function matches the
audited root-cause function and its reported access-control violation is
semantically consistent with the annotated root cause. Transition candidates,
secondary effects, and nonterminal witness
records remain available as evidence artifacts. Precision, Recall, and F1 in
Tables~\ref{tab:cve-confusion} and \ref{tab:defi-confusion} use final
root-cause decisions exclusively, keeping intermediate evidence volume outside
the scoring boundary.

The same separation also applies to target evidence. A retained witness may
support inspection of a target, and an \relname{Enables} relation may explain a
downstream effect, but neither is promoted to a positive report unless the final
policy comparison accepts the root-cause finding under the shared function
protocol. Appendix~C defines the counting units used for these records.

\subsection{E.2 Layered Replay of CVE-2020-17753}

The \code{TokenSale} contract checks \code{tx.origin == owner} in
\code{addMeByRC} but writes \code{rc[msg.sender] = true}. An owner-originating
call through an attacker-controlled relay stores that relay
persistently as an authorized RC. The same relay can later satisfy the
\code{rc[msg.sender]} guard in \code{buyFromRC}. STAV localizes this mismatch
at \path{TokenSale.addMeByRC.w1} and connects the root action to the downstream
effect with an explicit link in the derived \relname{Enables} relation.

The root witness reaches the capability-grant transition. A secondary
witness linked by the derived \relname{Enables} relation recovers the exact two-action sequence
$[\code{addMeByRC},\code{buyFromRC}]$. A controlled source-level replay with
local token and rate dependencies isolates the authorization sequence. It
confirms the action order and the authorization-state evolution. It also
confirms the isolated sequence under the replay harness.
Table~\ref{tab:cve-replay-chain} joins these evidence layers.

\begin{table}[t]
\centering
{\small
\setlength{\tabcolsep}{2pt}
\begin{tabularx}{\columnwidth}{@{}>{\bfseries}L{0.20\columnwidth} L{0.28\columnwidth} Y@{}}
\toprule
\tablehead
Evidence layer & Artifact or check & Observed result \\
\midrule
Target grounding & \path{TokenSale.addMeByRC.w1} with owner/admin policy on \code{rc} & The origin check authenticates \code{tx.origin}, while the membership write binds \code{msg.sender}. The target and typed policy record align. \\
Root reachability & Root witness $[\code{addMeByRC}]$ & Retained symbolic reachability record for the capability-grant transition. \\
Cross-transaction link & Secondary witness\newline
\code{addMeByRC}\newline $\rightarrow$ \code{buyFromRC} &
The derived \relname{Enables} relation recovers the exact two-action order and downstream effect. \\
Controlled replay & Source-level harness with local token/rate dependencies & The unregistered relay is rejected. The registered relay sets \code{rc[relay]} and completes the purchase. The replay confirms the intended action order. \\
\bottomrule
\end{tabularx}}
\caption{Layered replay evidence for CVE-2020-17753. Each row documents the
same target at one recorded stage.}
\label{tab:cve-replay-chain}
\end{table}

\subsection{E.3 Interpretation and Traceability}

The replay table follows the same target from localization through execution
evidence and policy comparison on the reached state. Function-anchor scoring
remains primary for root anchors. Appendix~C defines the counting units used for
function reports and target evidence, while Appendix~D reports the aggregate
counts used by the main text.

\FloatBarrier

\section{Appendix F. Scope and Validity}

\subsection{F.1 Evidence and Execution Boundaries}

STAV connects latent authorization policy recovery to witness-guided state
exploration through source grounding, semantic interpretation, and symbolic
execution feedback. Source grounding ties a policy or action to real code. The
Policy Agent interprets the authorization meaning of that evidence, and the
Witness Agent proposes the next transaction. Symbolic execution acts as the
Witness Agent's stateful environment: it determines whether the proposed
transaction can commit and returns source-linked state changes or conflicts.

These forms of evidence address different questions. Policy grounding supports
an authorization hypothesis, symbolic execution constructs and checks a
model-backed witness, and concrete EVM replay validates that the instantiated
transaction sequence executes its target and reproduces the reported
target effect. STAV therefore records policy evidence, the agent action trace,
the transaction witness, solver status, and replay outcome separately.

An unresolved result may arise from incomplete source, unsupported semantics,
UNKNOWN, or TIMEOUT. It is reported separately from any nonviolation result.

\subsection{F.2 Independent Policy Correctness}

PolicyAudit separates source grounding from business-policy correctness. STAV
exactly agrees with independently adjudicated policies on 170 of 180 targets
(94.4\%). Evidence
Support is reported separately because a correct policy may still lack complete
source citations for all resolved fields. Public-safe decisions are accounted
for in the policy audit and end-to-end FN/FP outcomes rather than treated as
verified reachability results.

\subsection{F.3 Transaction Evidence}

The DeFi run retains a target-matched witness for 97 of 102 source-distinct
target-level evidence records, and 92 records carry SMT-backed reachability
evidence. All 92 were concretized from their stored witnesses and replayed
successfully in an EVM execution harness (92/92), committing the reported target
and reproducing its recorded effect. This replay result establishes concrete
executability; policy correctness and TP/FP status remain separate. The 10
direct-entry diagnostics
without complete models are \textsc{Unresolved} and excluded from TP/FP
counting. The 298 satisfiable witness records include 24 multi-transaction
traces across 10 packages. The per-finding replay records retain the harness,
concrete transaction sequence, target identifier, and observed effect;
Appendix~E illustrates this chain for the motivating case. Global shortest-path
and deletion minimality remain outside the evaluated claim.

\subsection{F.4 Agent Evaluation}

The end-to-end interventions compare the full system with no execution
feedback, no SMT validation, and deterministic BFS under the same 72-package
function-report protocol. Their distinct error signatures separate repair from
feasibility: removing feedback loses true positives, removing SMT admits
infeasible reports, and BFS loses the caller--resource bindings required by
later target calls. The BFS intervention replaces blocker interpretation,
producer selection, and binding synthesis together, so its 24.8\% F1 measures
the practical contribution of the complete proposal protocol. This result is
interpreted at the protocol level.

\subsection{F.5 Scope and Validity}

STAV currently targets authorization policies that can be expressed as an
expected caller--resource relationship. Other security properties would
require different policy schemas and verification conditions.

Incomplete source code, dynamic dispatch, unsupported external behavior, and
partial Solidity semantics may prevent the construction of a complete symbolic
execution. Witness construction extends an accepted prefix incrementally with
an adaptive transaction depth. When source-visible behavior
or an explicit summary for an external component is unavailable, STAV
returns an unresolved result and leaves the target's safety undecided.

PolicyAudit supplies each method with a target and thereby isolates policy
inference; it does not evaluate whether a method discovers the target
transition from the complete contract. Its gold policies use external incident
and project evidence unavailable to the evaluated systems, but such evidence may
reflect post-incident understanding, and public incidents may also appear in
pretraining data for general-purpose models. Temperature-zero decoding and a
shared model endpoint make runs comparable but do not establish independence
from memorized public analyses.

The semantic-equivalence review uses the same deterministic policy-template
language as the vulnerability decision. The audit therefore measures
compatibility with the paper's caller--resource policy schema rather than
arbitrary authorization specifications. The LLM-based results are reported as point estimates from the
recorded runs; we do not claim confidence intervals or paired significance tests
for API nondeterminism. Baseline prompts, parsers, versions, manifests, and
case-level outputs are part of the accompanying artifact flow, while the PDF
summarizes only the comparison protocol. Newly written protocols, unseen
authorization patterns, anonymized or post-training incidents, and systematically
obfuscated contracts remain useful settings for future generalization studies.